\documentclass[twocolumn,sn-mathphys-num]{sn-jnl}
\usepackage{makecell}
\usepackage{tabularx}
\usepackage{microtype}
\usepackage[htt]{hyphenat}
\usepackage{float}
\usepackage{capt-of}
\usepackage{tikz}
\definecolor{orcidgreen}{HTML}{A6CE39}
\newcommand{\orcidicon}{\begin{tikzpicture}[baseline=-0.6ex]\fill[orcidgreen] (0,0) circle (0.75ex);\node[text=white,font=\sffamily\bfseries,scale=0.45] at (0,0) {iD};\end{tikzpicture}}
\newcommand{\myorcid}[1]{\,\href{https://orcid.org/#1}{\orcidicon}}

\usepackage{graphicx}%
\usepackage{multirow}%
\usepackage{amsmath,amssymb,amsfonts}%
\usepackage{amsthm}%
\usepackage{mathrsfs}%
\usepackage[title]{appendix}%
\usepackage{xcolor}%
\usepackage{textcomp}%
\usepackage{manyfoot}%
\usepackage{booktabs}%
\usepackage{algorithm}%
\usepackage{algorithmicx}%
\usepackage{algpseudocode}%
\usepackage{listings}%

\theoremstyle{thmstyleone}%
\theoremstyle{thmstyletwo}%

\theoremstyle{thmstylethree}%

\begin{document}
\title{Efficient Layer Selection and Downstream Architecture Comparison for Frozen SSL-Based Cross-Corpus Speech Emotion Recognition}

\author[1]{\fnm{Rımaz} \sur{ALASAAF}\myorcid{0009-0009-9296-6112}}\email{rimaz.alasaaf@stu.fsm.edu.tr}

\author[2]{\fnm{Canan Zehranur} \sur{GÖKMEN}\myorcid{0009-0001-8614-2936}}\email{cananzehranur.gokmen@stu.fsm.edu.tr}

\author[2]{\fnm{Esra} \sur{AYKUT}\myorcid{0009-0001-9433-1585}}\email{esra.aykut@stu.fsm.edu.tr}

\author*[1]{\fnm{Mahmud Esad} \sur{ARAR}\myorcid{0000-0002-7472-4189}}\email{mearar@fsm.edu.tr}
\affil[1]{\orgdiv{Department of Electrical and Electronics Engineering}, \orgname{Fatih Sultan Mehmet Vakif University}, \orgaddress{\city{İstanbul}, \postcode{34015}, \country{Türkiye}}}

\affil[2]{\orgdiv{Department of Biomedical Engineering}, \orgname{Fatih Sultan Mehmet Vakif University}, \orgaddress{\city{İstanbul}, \postcode{34015}, \country{Türkiye}}}


\abstract{Frozen self-supervised encoders avoid the cost of fine-tuning for speech emotion recognition (SER), but their cross-corpus transfer, and how much of the encoder is needed, are less clear. We built three cross-corpus scenarios from four acted English corpora (CREMA-D, RAVDESS, SAVEE, and TESS) with six shared emotions and made every selection on source-corpus validation data. WavLM, HuBERT, and wav2vec 2.0 did not differ significantly; WavLM was kept for its highest validation unweighted average recall (UAR), although wav2vec 2.0 had a slightly higher mean target-corpus UAR. A bidirectional long short-term memory network with multi-head self-attention gave the highest mean UAR of three downstream models, but the same network without attention was better on RAVDESS. The sixth Transformer layer was the best of 13 WavLM representation levels: over five seeds, its mean target-corpus UAR was 57.5\%, against 58.0\% for a learnable weighted sum of all levels. This difference was not significant, but equivalence within two UAR points could not be shown. Removing the upper six layers left the predictions unchanged and cut latency by 33\% on GPU and 30\% on CPU and encoder parameters by 45\%. Corpus identity remained linearly decodable at every layer, so reduced corpus information does not explain the intermediate-layer advantage. Every self-supervised configuration outperformed an extended Geneva Minimalistic Acoustic Parameter Set (eGeMAPS) baseline, the final one by 28.9 UAR points. Intermediate-layer truncation is therefore a cheaper alternative to full aggregation. Findings are limited to acted English speech, three to five seeds, and target corpora with few speakers.}




\maketitle
\section{Introduction}\label{sec1}

Speech signals carry rich acoustic and prosodic cues that reflect the speaker's emotional state alongside linguistic content. Speech emotion recognition (SER) aims to automatically model these signals and has attracted considerable research interest in a wide range of application domains, including human--computer interaction, call centre analytics, mental health monitoring, and educational technology \cite{elayadi2011}. Despite steady progress, the ability of SER systems to generalise across different datasets remains limited; evaluating a model trained on one corpus against an unseen corpus, a setting called cross-corpus SER, can lead to marked performance degradation due to variability in speakers, recording conditions, language, and emotional expression style \cite{schuller2010}. This limitation raises an important research question not only for approaches based on handcrafted acoustic features, but also for learned representations: to what extent can such representations transfer across corpora?

In recent years, self-supervised learning (SSL) models pre-trained on large amounts of unlabelled speech data have introduced a significant paradigm shift in speech representation learning. Models such as wav2vec 2.0 \cite{baevski2020}, HuBERT \cite{hsu2021}, and WavLM \cite{chen2022} learn general-purpose representations from raw speech using different pre-training objectives, and these representations have demonstrated strong performance across a wide range of tasks, from automatic speech recognition (ASR) to emotion recognition \cite{yang2021}. The emergence of these models has brought two predominant usage paradigms to SER: fine-tuning the encoder on target-task data and using the encoder as a frozen feature extractor. Although fine-tuning generally yields higher absolute performance, it has been shown to substantially alter the internal representations learned during pre-training, raising questions about the extent to which the original pre-trained knowledge is preserved during task-specific adaptation \cite{wagner2023}. Using frozen representations, by contrast, offers a computationally efficient alternative and allows the relative quality of representations learned by different SSL encoders to be compared in a more controlled manner \cite{pepino2021,yang2021}.

However, the performance of frozen SSL-based cross-corpus SER systems depends not only on the choice of encoder but also on how the representations are processed. First, which SSL encoder---wav2vec 2.0, HuBERT, or WavLM---produces more discriminative representations for emotion recognition varies with the dataset and the experimental protocol \cite{pastor2023,wu2024open}. Second, the design of the downstream architecture placed on top of the frozen representations---specifically, whether self-attention layers are combined with, or replaced by, simple feed-forward modules---can have a decisive effect on performance \cite{fang2023}. Third, emotional information is not distributed homogeneously across the layers of an SSL encoder; intermediate layers have been reported to produce more discriminative representations than the final layer in some settings \cite{li2023,ioannides2023}. Although these three axes have been addressed separately in the literature, few studies have examined them jointly under a common experimental protocol, and the trade-off between layer selection, cross-corpus performance, and computational cost has received limited attention.

This work presents a three-stage framework that successively evaluates encoder selection, downstream architecture design, and layer selection in frozen SSL-based cross-corpus SER under a shared experimental protocol, comparing the selected layer with learnable weighted aggregation in terms of both unweighted average recall (UAR) and end-to-end inference cost. Experiments are conducted in three cross-corpus scenarios in which CREMA-D is always used for training and RAVDESS, TESS, and SAVEE each serve as an unseen target corpus. The main contributions of this work are as follows:

\begin{itemize}
\item Frozen representations from wav2vec~2.0, HuBERT, and WavLM are compared under a common experimental protocol in a cross-corpus SER setting.
\item Three downstream architectures of increasing modelling capacity---an attentive pooling-based multilayer perceptron (MLP), a bidirectional long short-term memory (BiLSTM) network, and a BiLSTM with multi-head self-attention (MHSA)---are systematically evaluated, and the effect of downstream design on frozen representations is quantified.
\item The 13 representation levels of WavLM are examined individually; a single intermediate layer (Layer~6) attains a mean cross-corpus UAR within 0.5 points of learnable weighted aggregation of all 13 levels, although equivalence within a $\pm$2-point margin is not established across seeds.
\item Truncating the encoder after its sixth Transformer block preserves the Layer~6 model's predictions and reduces end-to-end inference latency by approximately 33\% on GPU and 30\% on CPU, encoder parameters by 45\%, and peak GPU memory by 35\%.
\item Layer-wise linear probing shows that corpus identity remains decodable at every representation level, and all frozen SSL configurations outperform a classical eGeMAPS baseline by a wide margin.
\end{itemize}

The remainder of the paper is organised as follows. Section~2 reviews the related literature, Section~3 describes the experimental methods, Section~4 presents and discusses the results, and Section~5 concludes the paper.
\section{Related Work}

SSL models pre-trained on large amounts of unlabelled speech have emerged as a powerful alternative to handcrafted features for SER \cite{yang2021}. wav2vec~2.0 identifies the true quantised latent representation of each masked time step among distractors with a contrastive objective \cite{baevski2020}, HuBERT predicts offline-clustered hidden units at masked time steps \cite{hsu2021}, and WavLM combines masked prediction with a denoising objective for noisy and overlapping speech \cite{chen2022}. The SUPERB benchmark evaluated such representations across tasks, including SER, with lightweight prediction heads on top of frozen encoders \cite{yang2021}.

Regarding the two usage paradigms, Wagner et al.\ \cite{wagner2023} fine-tuned wav2vec 2.0 and HuBERT variants for dimensional emotion recognition and showed that fine-tuning the Transformer layers is particularly important for valence, whereas Pepino et al.\ \cite{pepino2021} classified frozen wav2vec 2.0 features with shallow networks and showed that a learnable combination of encoder layers outperforms the final layer alone. In cross-corpus settings, Pastor et al.\ \cite{pastor2023} found that the benefit of augmenting training data with additional corpora varied with the test corpus, the representation model, and the downstream classifier, and Chauhan et al.\ \cite{chauhan2024} combined audio and text for multimodal recognition across four corpora, including a cross-corpus analysis. Under unified multi-dataset protocols, EMO-SUPERB compared 16 SSL models on six SER datasets \cite{wu2024open}, and Uniyal and Abrol \cite{uniyal2025} studied fine-tuning strategies, imbalance-aware losses, and layer freezing on the naturalistic MSP-Podcast corpus. More recently, emotion2vec introduced a universal emotion representation model pre-trained by self-supervised online distillation \cite{ma2024emotion2vec}, EmoBox provided a multilingual intra- and cross-corpus benchmark \cite{ma2024emobox}, and the Odyssey 2024 and Interspeech 2025 challenges on MSP-Podcast \cite{lotfian2019msppodcast} adopted SSL-based baselines \cite{goncalves2024odyssey,naini2025interspeech}. Multi-corpus transfer learning \cite{gerczuk2023emonet} and parameter-efficient adaptation of pre-trained speech models \cite{feng2023peftser} have also been investigated.

Regarding the downstream architecture, Fang et al.\ \cite{fang2023} showed with block architecture search that a simple feed-forward network can be competitive with Transformer blocks when SSL representations are sufficiently powerful, and Ioannides et al.\ \cite{ioannides2023} aggregated the Transformer layer outputs of encoders such as WavLM and HuBERT to obtain paralinguistic representations that generalised to unseen languages. Regarding layer selection, Li et al.\ \cite{li2023} reported that single intermediate wav2vec 2.0 layers can match layer averaging while the final layer performs worst under some conditions, and D'Asaro et al.\ \cite{dasaro2024} found that wav2vec 2.0 benefits more from early and intermediate layers and Whisper from the final layer. Layer-wise analyses of SSL models more broadly have shown that phonetic and word-level information peaks in intermediate layers and depends on the pre-training objective \cite{pasad2023comparative,pasad2024words}, and Chiu et al.\ \cite{chiu2024} showed for ASR that learnable layer selection can outperform weighted-sum aggregation.

These axes---encoder comparison, downstream architecture, cross-corpus generalisation, and layer selection---are typically addressed in separate studies. Studies that compare WavLM, HuBERT, and wav2vec 2.0 under the same frozen protocol, examine downstream architectures on the selected representation, and compare individual WavLM layers with weighted-sum aggregation in terms of both cross-corpus performance and inference cost remain limited. This work addresses this gap with a three-stage framework under a single shared experimental protocol.
\section{Experimental Methods}
\begin{figure*}[h]
\centering
\includegraphics[width=\textwidth]{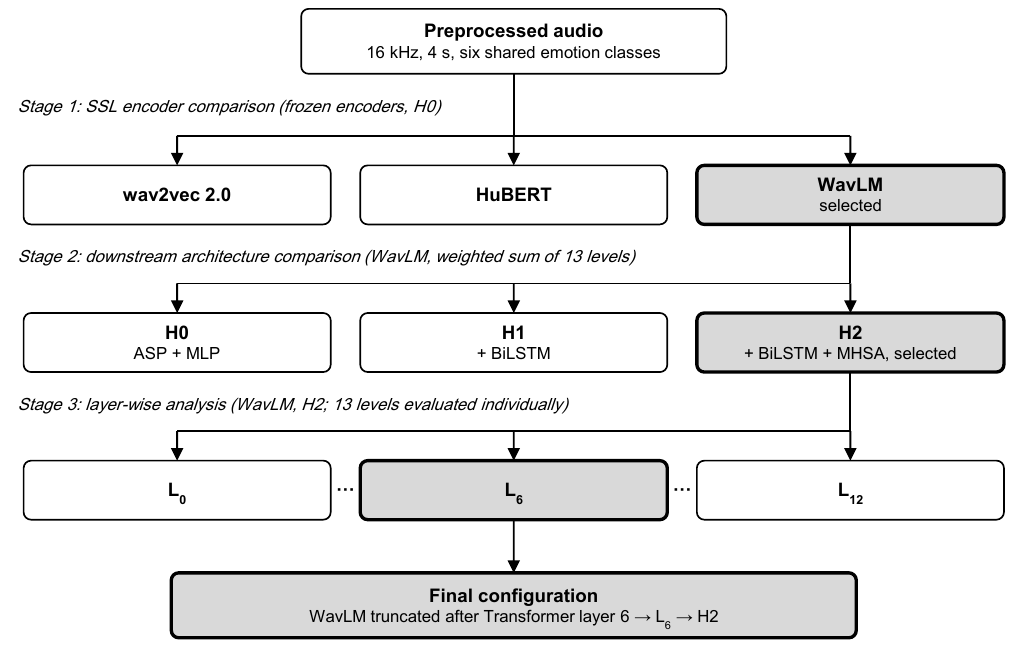}
\caption{Three-stage experimental pipeline. Shaded boxes with bold borders indicate the configuration selected at each stage on the basis of mean source-corpus validation UAR; the final configuration uses WavLM truncated after its sixth Transformer layer. ASP: attentive statistics pooling}\label{fig:pipeline}
\end{figure*}
Figure~\ref{fig:pipeline} provides an overview of the three-stage experimental framework adopted in this study.
\subsection{Datasets and Cross-Corpus Scenarios}

Four publicly available English acted emotional speech corpora were used: the Crowd-sourced Emotional Multimodal Actors Dataset (CREMA-D) \cite{cao2014}, the Ryerson Audio-Visual Database of Emotional Speech and Song (RAVDESS) \cite{livingstone2018}, the Toronto Emotional Speech Set (TESS) \cite{dupuis2020}, and the Surrey Audio-Visual Expressed Emotion (SAVEE) database \cite{jackson2014savee}. They differ in speaker count, demographic composition, size, and recording conditions, and their combined use under shared emotion labels has precedent in the literature \cite{zielonka2022}. A unified record list associating each audio file with its dataset, speaker, and emotion label was built with a dataset-specific parser (filename codes for CREMA-D and RAVDESS, speaker and emotion abbreviations for SAVEE, and folder and filename labels for TESS); dataset names were prepended to speaker identifiers to avoid collisions, and only audio-only speech recordings were retained.

Only the six emotions present in all four corpora---anger, disgust, fear, happiness, neutral, and sadness---were retained (Table~\ref{tab:datasets}). CREMA-D contains recordings from 91 actors and covers exactly the six shared classes, so no class was removed. From RAVDESS, the speech recordings of 24 professional actors, 12 female and 12 male, were used after the calm and surprise classes were removed. TESS contains recordings from two female speakers aged 26 and 64, and its pleasant-surprise class was removed. SAVEE contains recordings from four male speakers, and its surprise class was removed. No subsampling, oversampling, or class balancing was applied; the ratio between the most and least represented classes is 1.17 for CREMA-D, 2.00 for RAVDESS, where the neutral class is half the size of the others, 2.00 for SAVEE, where it is twice the size, and 1.00 for TESS (Table~\ref{tab:emotions}, Appendix~\ref{app:data}). UAR is therefore used as the primary metric, complemented by macro-F1 and accuracy.

Each CREMA-D recording carries two types of emotion labels: the emotion that the actor was instructed to portray (the intended label), encoded in the filename, and the emotion perceived by crowd-sourced raters \cite{cao2014}. The intended labels were used, which keeps the label definition consistent across all four corpora because RAVDESS, TESS, and SAVEE likewise provide intended labels.

\begin{table*}[h]
\caption{Record selection applied to each dataset. Initial counts reflect audio-only speech recordings before shared emotion class filtering}\label{tab:datasets}
\begin{tabular*}{\textwidth}{@{\extracolsep\fill}lcccc@{\extracolsep\fill}}
\toprule
Corpus & Speakers & Initial & Removed class(es) & Retained \\
\midrule
CREMA-D & 91 & 7,442 & -- & 7,442 \\
RAVDESS & 24 & 1,440 & calm, surprise & 1,056 \\
TESS & 2 & 2,800 & pleasant surprise & 2,400 \\
SAVEE & 4 & 480 & surprise & 420 \\
\midrule
Total & 121 & 12,162 & 844 recordings & 11,318 \\
\bottomrule
\end{tabular*}
\end{table*}

Three leave-one-corpus-out scenarios were constructed in which one corpus is held out entirely for testing and the remaining three are used for training and validation. CREMA-D, which has by far the largest speaker pool, was retained as a source corpus in all scenarios. The fourth leave-one-corpus-out scenario, CC1, in which CREMA-D would be held out, was not included because the remaining three corpora provide only 30 training speakers in total. In the three evaluated scenarios, CC2, CC3, and CC4, the target corpus is RAVDESS, TESS, and SAVEE, respectively. Within the source corpora, speakers were split approximately 80/20 into training and validation sets, giving 73 and 18 speakers for CREMA-D, 20 and 4 for RAVDESS, and 3 and 1 for SAVEE; both TESS speakers were assigned to training whenever TESS was a source corpus. All target-corpus speakers were placed exclusively in the test set. The speaker-disjoint splits were constructed once and held fixed across all experiments (Table~\ref{tab:splits}), since random splits that ignore speaker identity can inflate SER performance estimates \cite{zielonka2022}.

\begin{table*}[!t]
\caption{Sample and speaker counts for the three cross-corpus evaluation scenarios. Speaker counts are reported as Train / Validation / Test. CR: CREMA-D; RV: RAVDESS; SV: SAVEE; TS: TESS}\label{tab:splits}
\setlength{\tabcolsep}{3pt}%
\begin{tabular*}{\textwidth}{@{\extracolsep\fill}llccccc@{\extracolsep\fill}}
\toprule
Scenario & Source corpora & Target & Train & Val & Test & Speakers (Tr/V/Te) \\
\midrule
CC2 & CR, TS, SV & RAVDESS & 8,687 & 1,575 & 1,056 & 78 / 19 / 24 \\
CC3 & CR, RV, SV & TESS & 7,167 & 1,751 & 2,400 & 96 / 23 / 2 \\
CC4 & CR, RV, TS & SAVEE & 9,252 & 1,646 & 420 & 95 / 22 / 4 \\
\bottomrule
\end{tabular*}
\end{table*}

\subsection{Preprocessing}\label{sec:preproc}

All recordings were passed through the same deterministic preprocessing pipeline, applied independently to each recording; no dataset-level normalisation statistics were used, so that no information from the target corpus could reach the training process, and no data augmentation was applied. Recordings not natively sampled at 16\,kHz were resampled to 16\,kHz with \texttt{librosa} \cite{mcfee2015librosa}, as required by all three SSL checkpoints \cite{chen2022,hsu2021,baevski2020}; multi-channel recordings were converted to mono, and files were checked for NaN and infinite values.

Each recording was then (i) mean-subtracted to remove DC offset, (ii) trimmed of low-energy leading and trailing regions with \texttt{librosa.effects.trim()} (\texttt{top\_db}\,=\,30, other parameters at their defaults), and (iii) peak-normalised to a maximum absolute amplitude of 0.95 (recordings with a peak below $10^{-8}$ were left unscaled). The effect of these steps on the encoder input depends on the feature-extractor configuration of each checkpoint (Table~\ref{tab:fe_audit}). For HuBERT and wav2vec~2.0, the feature extractor applies utterance-level zero-mean, unit-variance normalisation, which cancels the gain introduced by peak normalisation and largely removes any residual offset; for WavLM, whose feature extractor does not normalise the waveform, mean subtraction and peak normalisation together determine the input amplitude. Peak normalisation removes absolute level differences between recordings, which can carry emotion information, for example between anger and sadness. However, absolute recording level also depends on recording gain and microphone distance, which differ across corpora, so absolute level cues are unlikely to transfer reliably across corpora. The intensity contour within each recording, by contrast, is preserved. Because only leading and trailing silences were trimmed, internal pauses, which can carry information for emotions such as sadness and fear, were retained. 

Based on the duration statistics of the four corpora (Fig.~\ref{fig:duration}, Appendix~\ref{app:data}), a common input length of 4\,s (64,000 samples) was adopted. Shorter recordings were zero-padded on the right and longer recordings were centre-cropped; after silence trimming, 98.7\% of the recordings were padded and only 1.3\% were cropped (Table~\ref{tab:padding}), so the chosen length preserves the full content of nearly all recordings. A binary validity mask marking genuine samples (1) and padded positions (0) was stored with each recording as a compressed NPZ file, together with its metadata.

\subsection{SSL Encoders and Representation Extraction}

Three SSL models were evaluated in their Base configurations: wav2vec~2.0 (\texttt{facebook/wav2vec2-base}) \cite{baevski2020}, HuBERT (\texttt{facebook/hubert-base-ls960}) \cite{hsu2021}, and WavLM (\texttt{microsoft/wavlm-base}) \cite{chen2022}. Each comprises a convolutional feature encoder followed by 12 Transformer blocks with 768-dimensional hidden states, and all three were pre-trained on the 960\,h of LibriSpeech \cite{panayotov2015}, which limits confounding effects of model scale and pre-training data and allows differences to be attributed mainly to the pre-training objectives; WavLM additionally uses a denoising objective and a gated relative position bias \cite{chen2022}. The models were loaded via the Hugging Face Transformers library \cite{wolf2020} and used as frozen encoders in evaluation mode throughout.

Each waveform was processed with the \texttt{Wav2Vec2FeatureExtractor} of the respective checkpoint in its default configuration (Table~\ref{tab:fe_audit}). The feature extractors of wav2vec~2.0 and HuBERT return no attention mask; following the Hugging Face Transformers documentation~\cite{hf_wav2vec2_docs}, which recommends not passing one for these checkpoints, the zero-padded inputs were forwarded without an attention mask. The WavLM feature extractor returns an attention mask, so the validity mask was passed as the attention mask. Each utterance was forwarded with \texttt{output\_hidden\_states=True}, yielding 13 representation levels: the output of the feature projection and positional convolutional embedding prior to the first Transformer block ($L_0$) and the outputs of the 12 Transformer blocks ($L_1$--$L_{12}$); throughout this paper, these representation levels are also referred to as layers. For the 4-s inputs, each level has shape $199 \times 768$, giving $\mathbf{Z} \in \mathbb{R}^{13 \times 199 \times 768}$ per utterance. The representations were cached offline in \texttt{float16} together with labels and speaker identifiers, so that identical encoder outputs were used in all subsequent experiments.

\begin{table*}[h]
\caption{Feature-extractor settings used for each SSL checkpoint}\label{tab:fe_audit}
\small\setlength{\tabcolsep}{4pt}%
\begin{tabular*}{\textwidth}{@{\extracolsep\fill}lccc@{\extracolsep\fill}}
\toprule
Checkpoint & \texttt{do\_normalize} & \texttt{return\_attention\_mask} & Mask passed \\
\midrule
\texttt{facebook/wav2vec2-base} & True & False & No \\
\texttt{facebook/hubert-base-ls960} & True & False & No \\
\texttt{microsoft/wavlm-base} & False & True & Yes \\
\bottomrule
\end{tabular*}
\end{table*}

All three encoders were compared under identical waveform preprocessing, data splits, downstream baseline architecture, training configuration, and seed protocol; apart from the pre-trained checkpoint itself, only the input normalisation and attention-mask handling prescribed by each checkpoint's feature extractor differed. This first stage was designed to compare the relative discriminability of the representations under controlled conditions rather than to maximise absolute SER performance.

\subsection{Downstream Architectures}

\begin{figure*}[h]
\centering
\includegraphics[width=\textwidth]{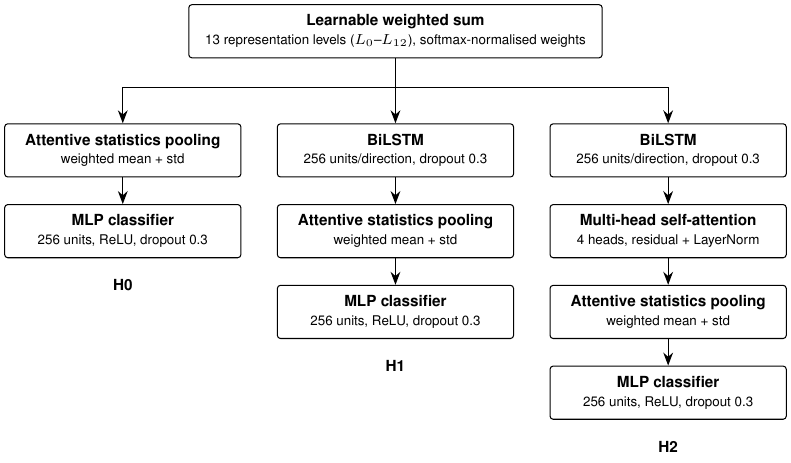}
\caption{Downstream architectures H0, H1, and H2. All three share the learnable weighted sum of the 13 representation levels as the first step; in the layer-wise analysis and the final configuration, this step is replaced by a single representation level}\label{fig:architectures}
\end{figure*}

Three downstream architectures---H0, H1, and H2---were constructed incrementally, each adding one block to the previous one, so that the effect of increasing downstream capacity can be interpreted directly (Fig.~\ref{fig:architectures}). All three begin with a learnable weighted sum of the 13 representation levels, whose softmax-normalised weights are learned during training \cite{yang2021,pepino2021}.

\textbf{H0} applies attentive statistics pooling (ASP) \cite{okabe2018}, which assigns a learnable attention weight to each frame, as in attention-based pooling for SER \cite{mirsamadi2017}, and concatenates the attention-weighted mean and standard deviation, followed by an MLP classifier with one 256-unit hidden layer, ReLU activation, and dropout of 0.3. As the lowest-capacity variant, H0 was used in the encoder comparison to limit confounding effects of the downstream architecture. \textbf{H1} adds a single-layer BiLSTM (256 units per direction, dropout 0.3) before pooling, so that each frame is re-represented using past and future context \cite{lee2015}. \textbf{H2} adds an MHSA block \cite{vaswani2017} after the BiLSTM, allowing content-dependent relationships between all time steps \cite{li2019}; it uses 4 heads with an internal dropout of 0.15, followed by dropout of 0.3, a residual connection, and layer normalisation.

All architectures were trained identically with the Adam optimiser \cite{kingma2015}, cross-entropy loss, gradient clipping at 1.0, a batch size of 32, and at most 100 epochs, with early stopping after 10 epochs without improvement in validation UAR. The initial learning rate was $10^{-3}$ and was halved when the validation loss did not improve for 5 epochs. Unless stated otherwise, every configuration was trained with three random seeds (42, 123, and 2026).

\subsection{Layer Selection and Inference Cost}\label{sec:layersel}

To determine which representation level is most informative for cross-corpus SER, the 13 WavLM levels ($L_0$--$L_{12}$) were evaluated individually: the weighted sum was disabled and each $199 \times 768$ level was passed directly to H2, which was trained independently for each level with the same configuration and seeds. At each of the three stages, the selection criterion was the mean source-corpus validation UAR across CC2, CC3, and CC4; target-corpus data were not used for any selection decision. Under this criterion, WavLM, H2, and Layer~6 were selected; the validation UAR of all levels is reported in Table~\ref{tab:val_layers} (Appendix~\ref{app:data}). As a post hoc consistency check, the validation-based and test-based orderings of the levels were compared with Spearman rank correlation, and the optimism of selecting the best of 13 levels was quantified with a leave-one-scenario-out procedure (Section~\ref{sec:layerres}).

Beyond classification accuracy, the end-to-end inference cost from the raw waveform to the predicted class was measured for two deployable configurations. In the full configuration, all 12 Transformer layers of WavLM are executed, the 13 representation levels are combined by the learned weighted sum, and the result is passed to H2. In the truncated configuration, the encoder is physically truncated after the sixth Transformer block, so that layers 7--12 are never executed, and the output of the sixth block ($L_6$) is passed directly to H2. Both configurations use the trained H2 weights of the corresponding seed-42 models evaluated in Section~\ref{sec:l6_vs_ws}. Measurements were performed on 200 CC2 test utterances with batch size 1, 4-s inputs (64,000 samples) and float32 precision, on an NVIDIA A100-SXM4-40GB GPU and on the 6-thread x86-64 CPU of the same Google Colab instance. For each configuration, 50 warm-up runs were followed by 1,000 timed runs that cycled through the 200 utterances, so that each utterance was processed five times; \texttt{torch.cuda.synchronize()} was called before and after each GPU run, and latencies are reported as medians with interquartile ranges. In addition, the number of parameters, floating-point operations (FLOPs) per utterance, peak GPU memory during inference, measured with each configuration alone on the GPU, and the real-time factor (RTF), defined as latency divided by the 4-s input duration, were recorded. As a control, the downstream architecture alone was also timed with the representations already resident in GPU memory.

\subsection{Evaluation Metrics and Protocol}

The primary metric is UAR, the arithmetic mean of the per-class recall rates, which is the standard metric for class-imbalanced SER data \cite{schuller2009,schuller2010}:
\begin{equation}
\text{UAR} = \frac{1}{C} \sum_{i=1}^{C} \frac{\mathrm{TP}_i}{n_i},
\end{equation}
where $C = 6$ is the number of classes, $\mathrm{TP}_i$ the number of correctly predicted samples of class $i$, and $n_i$ the number of samples of class $i$. Accuracy and macro-F1 (the unweighted mean of the per-class F1 scores) are reported as additional metrics. Within each training run, the checkpoint with the highest validation UAR was used for test evaluation; the reported validation UAR values are therefore best-epoch values used to compare configurations under an identical procedure rather than independent performance estimates. Results are reported as mean $\pm$ standard deviation over seeds. All experiments were implemented in PyTorch and run on Google Colab.

\section{Results and Discussion}

\subsection{SSL Encoder Comparison}

Table~\ref{tab:ssl} presents the cross-corpus performance of the three SSL encoders under the H0 baseline architecture. On the source-corpus validation splits, WavLM attained the highest mean UAR (67.1\%), followed by HuBERT (66.6\%) and wav2vec~2.0 (66.1\%); WavLM was therefore selected as the encoder for subsequent stages. On the unseen target corpora, however, the ranking differed: wav2vec~2.0 reached a mean UAR of 49.4\%, WavLM 48.6\%, and HuBERT 41.6\%. wav2vec~2.0 exceeded WavLM in CC2 (53.5\% vs.\ 48.8\%) and CC3 (58.9\% vs.\ 54.3\%), whereas WavLM held a clear advantage in CC4 (42.6\% vs.\ 35.9\%), the scenario with the smallest target corpus. WavLM also achieved the highest mean accuracy (50.1\%) and macro-F1 (45.1\%). HuBERT's UAR in CC3 (38.2\%) and CC4 (35.6\%) was markedly lower than in CC2 (51.2\%). These results indicate that, under the checkpoint-specific feature-extraction settings, no single encoder dominates across all target corpora, and that the validation-based choice of WavLM does not correspond to a consistent target-corpus advantage in mean UAR. To test whether the encoder differences are statistically meaningful, a Friedman test \cite{friedman1937} was applied with the nine scenario--seed combinations (three scenarios $\times$ three seeds) as blocks, followed by the Nemenyi post hoc test \cite{demsar2006}. The differences among the three encoders were not significant either for target-corpus UAR ($\chi^2(2) = 1.56$, $p = 0.46$; mean ranks: wav2vec~2.0 1.78, WavLM 1.89, HuBERT 2.33) or for source-corpus validation UAR ($\chi^2(2) = 2.89$, $p = 0.24$; mean ranks: WavLM 1.56, HuBERT 2.11, wav2vec~2.0 2.33). The selection of WavLM therefore reflects its highest mean validation UAR rather than a statistically established advantage, and the subsequent stages should be interpreted as an analysis of WavLM representations rather than as evidence that WavLM is the best encoder for cross-corpus SER. Because the seeds within a scenario share the same data, the nine blocks are not fully independent, and these tests should be regarded as approximate.

WavLM's advantage in CC4 and in mean accuracy and macro-F1 may relate to its denoising objective and gated relative position bias \cite{chen2022}; however, given the small and scenario-dependent differences and the differences in pre-training objectives and in input normalisation and attention-mask handling between the encoders, no causal link can be established from the present experiments.
\begin{table*}[h]
\caption{Cross-corpus performance of SSL encoders under the H0 baseline architecture. Val UAR is computed on the source-corpus validation split; UAR, Acc (accuracy) and F1 (macro-F1) are computed on the held-out target corpus. Results are reported as mean $\pm$ std over three random seeds. Bold indicates the best mean value per column}\label{tab:ssl}
\setlength{\tabcolsep}{3pt}%
\begin{tabular*}{\textwidth}{@{\extracolsep\fill}llcccc@{\extracolsep\fill}}
\toprule
Encoder & Scenario & Val UAR & UAR & Acc & F1 \\
\midrule
\multirow{4}{*}{wav2vec 2.0} & CC2 & 0.646 $\pm$ 0.005 & 0.535 $\pm$ 0.017 & 0.498 $\pm$ 0.017 & 0.457 $\pm$ 0.025 \\
 & CC3 & 0.676 $\pm$ 0.003 & 0.589 $\pm$ 0.043 & 0.589 $\pm$ 0.043 & 0.530 $\pm$ 0.050 \\
 & CC4 & 0.660 $\pm$ 0.004 & 0.359 $\pm$ 0.009 & 0.327 $\pm$ 0.012 & 0.313 $\pm$ 0.016 \\
 & Mean & 0.661 & \textbf{0.494} & 0.471 & 0.433 \\
\midrule
\multirow{4}{*}{HuBERT} & CC2 & 0.664 $\pm$ 0.005 & 0.512 $\pm$ 0.044 & 0.516 $\pm$ 0.034 & 0.500 $\pm$ 0.041 \\
 & CC3 & 0.667 $\pm$ 0.002 & 0.382 $\pm$ 0.015 & 0.382 $\pm$ 0.015 & 0.306 $\pm$ 0.020 \\
 & CC4 & 0.667 $\pm$ 0.003 & 0.356 $\pm$ 0.045 & 0.329 $\pm$ 0.042 & 0.316 $\pm$ 0.054 \\
 & Mean & 0.666 & 0.416 & 0.409 & 0.374 \\
\midrule
\multirow{4}{*}{WavLM} & CC2 & 0.681 $\pm$ 0.003 & 0.488 $\pm$ 0.023 & 0.483 $\pm$ 0.015 & 0.439 $\pm$ 0.014 \\
 & CC3 & 0.656 $\pm$ 0.009 & 0.543 $\pm$ 0.039 & 0.543 $\pm$ 0.039 & 0.496 $\pm$ 0.045 \\
 & CC4 & 0.677 $\pm$ 0.008 & 0.426 $\pm$ 0.008 & 0.476 $\pm$ 0.007 & 0.417 $\pm$ 0.009 \\
 & Mean & \textbf{0.671} & 0.486 & \textbf{0.501} & \textbf{0.451} \\
\bottomrule
\end{tabular*}
\end{table*}

\subsection{Downstream Architecture Comparison}

Table~\ref{tab:heads} presents the performance of the three downstream architectures with WavLM representations. Adding a BiLSTM (H1) increased the mean target-corpus UAR from 48.6\% (H0) to 55.0\%, and adding MHSA (H2) increased it further to 56.9\%; H2 also attained the highest mean validation UAR (72.0\%, vs.\ 71.0\% for H1 and 67.1\% for H0) and was therefore selected. Downstream design thus has a substantial effect on mean UAR even with a frozen encoder, but the ranking of H1 and H2 depended on the target corpus. In CC2, H1 exceeded H2 by 7.1 UAR points (63.7\% vs.\ 56.6\%), well beyond the seed-level standard deviations (1.8 and 2.4 points), whereas H2 exceeded H1 by 11.9 points in CC3; the 1.9-point mean advantage of H2 therefore results from scenario-specific differences of opposite sign. This heterogeneity was not anticipated by the selection criterion, as H2 attained a slightly higher validation UAR than H1 in CC2 (71.8\% vs.\ 71.0\%). As a consequence of the staged design, the final configuration (Layer~6 with H2; 60.9\% in CC2 over three seeds, Table~\ref{tab:layers}, and 60.3\% over five seeds, Table~\ref{tab:comparison}) yields a lower CC2 UAR than H1 with weighted-sum aggregation (63.7\%); this limitation is discussed in Section~\ref{sec:limitations}.

The same Friedman--Nemenyi procedure was applied to the three architectures. For target-corpus UAR, the Friedman test was marginally significant ($\chi^2(2) = 6.00$, $p = 0.0498$), with mean ranks of 1.67 for both H1 and H2 and 2.67 for H0; none of the pairwise Nemenyi comparisons reached significance (H0 vs.\ H1 and H0 vs.\ H2: $p = 0.086$; H1 vs.\ H2: $p = 1.00$). For source-corpus validation UAR, the effect was clearly significant ($\chi^2(2) = 16.22$, $p < 0.001$; mean ranks: H2 1.11, H1 1.89, H0 3.00), with H2 and H1 both outperforming H0 ($p < 0.001$ and $p = 0.048$, respectively) but not differing significantly from each other ($p = 0.22$). Thus, adding temporal modelling to the baseline consistently improves validation UAR and improves target-corpus UAR on average, whereas the selection of H2 over H1 is not statistically supported.
\begin{table*}[h]
\caption{Cross-corpus performance of downstream architectures using frozen WavLM representations. Val UAR is computed on the source-corpus validation split; UAR, Acc (accuracy) and F1 (macro-F1) are computed on the held-out target corpus. Results are reported as mean $\pm$ std over three random seeds. Bold indicates the best mean value per column}\label{tab:heads}
\setlength{\tabcolsep}{3pt}%
\begin{tabular*}{\textwidth}{@{\extracolsep\fill}llcccc@{\extracolsep\fill}}
\toprule
Architecture & Scenario & Val UAR & UAR & Acc & F1 \\
\midrule
\multirow{4}{*}{H0} & CC2 & 0.681 $\pm$ 0.003 & 0.488 $\pm$ 0.023 & 0.483 $\pm$ 0.015 & 0.439 $\pm$ 0.014 \\
 & CC3 & 0.656 $\pm$ 0.009 & 0.543 $\pm$ 0.039 & 0.543 $\pm$ 0.039 & 0.496 $\pm$ 0.045 \\
 & CC4 & 0.677 $\pm$ 0.008 & 0.426 $\pm$ 0.008 & 0.476 $\pm$ 0.007 & 0.417 $\pm$ 0.009 \\
 & Mean & 0.671 & 0.486 & 0.501 & 0.451 \\
\midrule
\multirow{4}{*}{H1} & CC2 & 0.710 $\pm$ 0.002 & 0.637 $\pm$ 0.018 & 0.624 $\pm$ 0.015 & 0.609 $\pm$ 0.015 \\
 & CC3 & 0.713 $\pm$ 0.007 & 0.492 $\pm$ 0.018 & 0.492 $\pm$ 0.018 & 0.425 $\pm$ 0.038 \\
 & CC4 & 0.707 $\pm$ 0.003 & 0.521 $\pm$ 0.019 & 0.552 $\pm$ 0.020 & 0.513 $\pm$ 0.024 \\
 & Mean & 0.710 & 0.550 & 0.556 & 0.516 \\
\midrule
\multirow{4}{*}{H2} & CC2 & 0.718 $\pm$ 0.003 & 0.566 $\pm$ 0.024 & 0.563 $\pm$ 0.018 & 0.545 $\pm$ 0.023 \\
 & CC3 & 0.729 $\pm$ 0.004 & 0.611 $\pm$ 0.028 & 0.611 $\pm$ 0.028 & 0.574 $\pm$ 0.033 \\
 & CC4 & 0.712 $\pm$ 0.011 & 0.529 $\pm$ 0.015 & 0.568 $\pm$ 0.019 & 0.522 $\pm$ 0.023 \\
 & \textbf{Mean} & \textbf{0.720} & \textbf{0.569} & \textbf{0.581} & \textbf{0.547} \\
\bottomrule
\end{tabular*}
\end{table*}

\subsection{Layer-wise Analysis}\label{sec:layerres}

\begin{figure*}[h]
\centering
\includegraphics[width=\textwidth]{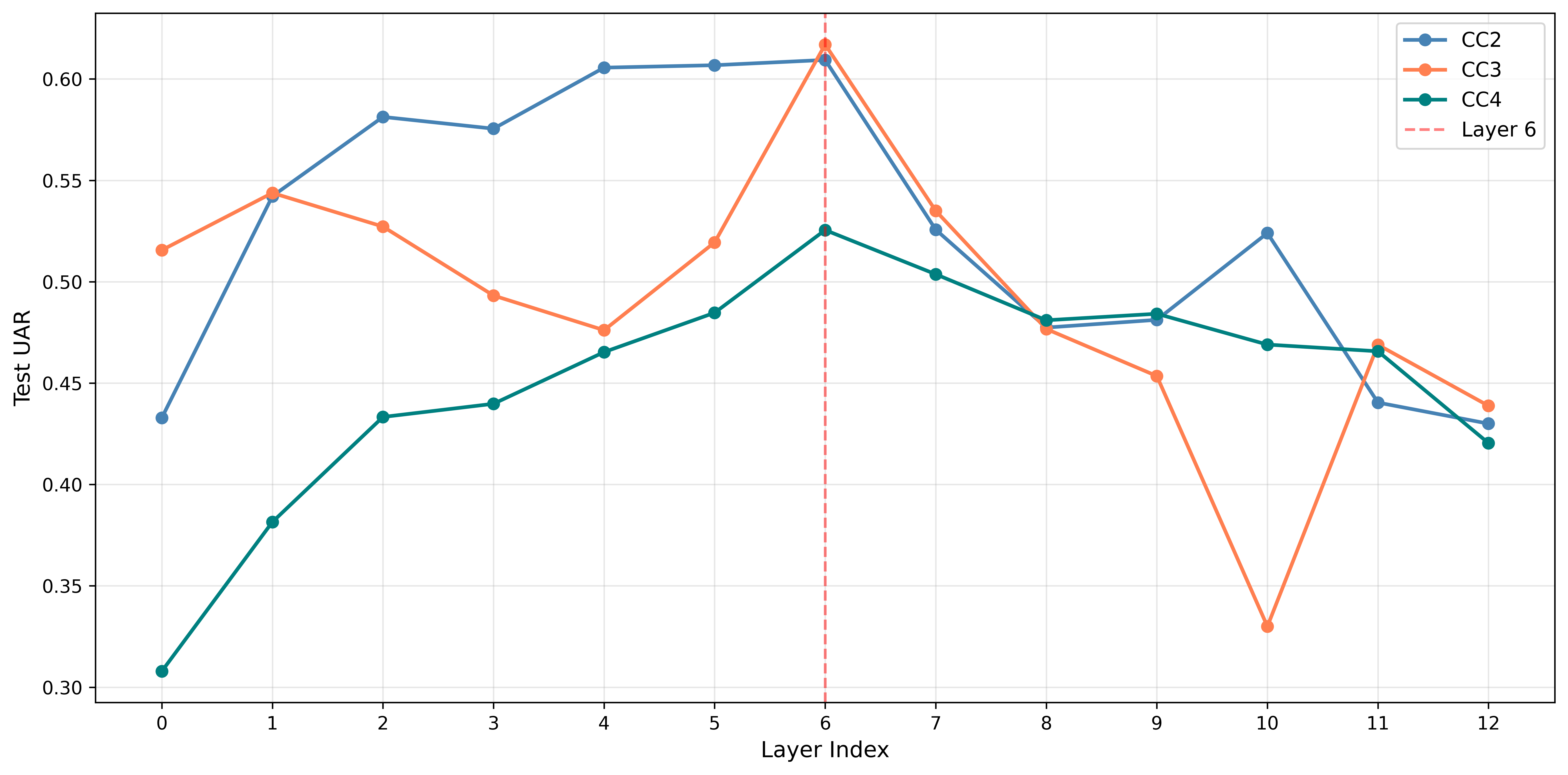}
\caption{Layer-wise \textbf{test} UAR for cross-corpus scenarios CC2 (RAVDESS), CC3 (TESS), and CC4 (SAVEE), averaged over three random seeds. The dashed line indicates Layer~6}\label{fig:layerwise}
\end{figure*}

Table~\ref{tab:layers} presents the individual test performance of all 13 WavLM representation levels using the H2 architecture. As illustrated in Fig.~\ref{fig:layerwise}, performance generally increases from the pre-Transformer representation ($L_0$) towards the intermediate layers and declines markedly in the upper layers. $L_0$ produced the lowest UAR value in CC4 (30.8\%), consistent with layer-wise analyses showing that the lowest levels of SSL encoders mainly encode acoustic rather than higher-level information~\cite{pasad2023comparative}; in CC2 and CC3, however, the lowest values occurred in the upper layers instead ($L_{12}$: 43.0\%; $L_{10}$: 33.0\%). Layer~6 achieved the highest UAR values in all three scenarios: 60.9\% $\pm$ 1.1\% in CC2, 61.7\% $\pm$ 4.3\% in CC3, and 52.6\% $\pm$ 1.4\% in CC4, indicating that upper-layer representations can be substantially less informative than intermediate ones for cross-corpus SER.

This advantage of intermediate over upper representation levels is consistent with previous findings for SSL-based emotion recognition~\cite{pepino2021,li2023}; its mechanism is examined with linear probes in Section~\ref{sec:probes}. Layer~6 also attained the highest source-corpus validation UAR in each of the three scenarios individually (Table~\ref{tab:val_layers}), but the orderings of the remaining layers differed between validation and test. The Spearman rank correlation between the validation and test UAR of the 13 representation levels was $\rho = 0.44$ ($p = 0.13$) in CC2, $\rho = 0.23$ ($p = 0.45$) in CC3, and $\rho = 0.87$ ($p < 0.001$) in CC4; for the scenario-averaged values it was $\rho = 0.74$ ($p = 0.004$), and pooling all 39 layer--scenario pairs yielded $\rho = 0.43$ ($p = 0.007$). Source-corpus validation UAR is therefore a moderate proxy for the target-corpus ranking: it identified the same top-ranked layer but only partially reproduced the ordering of the remaining layers, particularly in CC2 and CC3. To quantify the optimism introduced by selecting the maximum over 13 layers, a leave-one-scenario-out procedure was applied: the layer was selected on two scenarios and its test UAR was reported on the held-out third scenario, rotating over all three scenarios. Layer~6 was selected in every fold under both validation-based and test-based selection, so the held-out test UARs equal the Layer~6 values in Table~\ref{tab:layers} (mean 58.4\%). Because the same layer was chosen regardless of which scenario was held out, no selection-induced optimism was observed in the reported Layer~6 result; this estimate is, however, limited to the three evaluated scenarios.

\begin{table*}[h]
\caption{Layer-wise cross-corpus \textbf{test} UAR of WavLM representation levels using the H2 architecture. Results are reported as mean $\pm$ std over three random seeds. Bold indicates the highest UAR per column. Accuracy and macro-F1 for all levels are reported in Table~\ref{tab:layers_full} (Appendix~\ref{app:layers})}\label{tab:layers}
\begin{tabular*}{\textwidth}{@{\extracolsep\fill}lcccc@{\extracolsep\fill}}
\toprule
Layer & CC2 (RAVDESS) & CC3 (TESS) & CC4 (SAVEE) & Mean \\
\midrule
$L_0$ & 0.433 $\pm$ 0.019 & 0.516 $\pm$ 0.012 & 0.308 $\pm$ 0.015 & 0.419 \\
$L_1$ & 0.542 $\pm$ 0.040 & 0.544 $\pm$ 0.023 & 0.382 $\pm$ 0.020 & 0.489 \\
$L_2$ & 0.581 $\pm$ 0.012 & 0.527 $\pm$ 0.029 & 0.433 $\pm$ 0.025 & 0.514 \\
$L_3$ & 0.576 $\pm$ 0.009 & 0.493 $\pm$ 0.025 & 0.440 $\pm$ 0.011 & 0.503 \\
$L_4$ & 0.606 $\pm$ 0.010 & 0.476 $\pm$ 0.007 & 0.465 $\pm$ 0.022 & 0.516 \\
$L_5$ & 0.607 $\pm$ 0.026 & 0.519 $\pm$ 0.078 & 0.485 $\pm$ 0.014 & 0.537 \\
$L_6$ & \textbf{0.609 $\pm$ 0.011} & \textbf{0.617 $\pm$ 0.043} & \textbf{0.526 $\pm$ 0.014} & \textbf{0.584} \\
$L_7$ & 0.526 $\pm$ 0.045 & 0.535 $\pm$ 0.019 & 0.504 $\pm$ 0.007 & 0.522 \\
$L_8$ & 0.477 $\pm$ 0.008 & 0.477 $\pm$ 0.043 & 0.481 $\pm$ 0.027 & 0.478 \\
$L_9$ & 0.481 $\pm$ 0.050 & 0.454 $\pm$ 0.006 & 0.484 $\pm$ 0.011 & 0.473 \\
$L_{10}$ & 0.524 $\pm$ 0.042 & 0.330 $\pm$ 0.032 & 0.469 $\pm$ 0.005 & 0.441 \\
$L_{11}$ & 0.440 $\pm$ 0.044 & 0.469 $\pm$ 0.030 & 0.466 $\pm$ 0.017 & 0.458 \\
$L_{12}$ & 0.430 $\pm$ 0.047 & 0.439 $\pm$ 0.051 & 0.420 $\pm$ 0.016 & 0.430 \\
\bottomrule
\end{tabular*}
\end{table*}

\subsection{Layer-wise Probing of Emotion, Corpus, and Speaker Information}\label{sec:probes}

To examine whether the advantage of intermediate representation levels reflects corpus-invariant emotional information, three linear probes \cite{alain2017probes} were trained independently on each of the 13 WavLM representation levels. For each utterance, the representation of each level was averaged over time, yielding a 768-dimensional vector, and standardised using training-set statistics; each probe was a multinomial logistic regression with $L_2$ regularisation. The \emph{emotion probe} was trained on the source-corpus training split of each cross-corpus scenario, its regularisation strength was selected from $\{10^{-4}, 10^{-3}, 10^{-2}\}$ using source-corpus validation UAR only, and it was evaluated by target-corpus UAR. The \emph{corpus probe} (4 classes) was evaluated with speaker-disjoint five-fold cross-validation, and the \emph{speaker probe} (121 classes) with stratified five-fold cross-validation; both are reported as balanced accuracy because the class sizes differ substantially. Following the requirement that a corpus-invariant emotional representation should combine high emotion decodability with low corpus decodability, a selectivity index was defined as $S(l) = \mathrm{UAR}_{\mathrm{emo}}(l) - \mathrm{Acc}_{\mathrm{corpus}}(l)$. In addition, distributional distances between the six corpus pairs were computed at each level as the proxy A-distance \cite{bendavid2010theory}, $2(1-2\epsilon)$, where $\epsilon$ is the speaker-disjoint error of a linear corpus-pair classifier, and as the squared maximum mean discrepancy (MMD$^2$) \cite{gretton2012kernel} with a radial basis function kernel and median-heuristic bandwidth, each averaged over the six pairs.

\begin{figure*}[h]
\centering
\includegraphics[width=\textwidth]{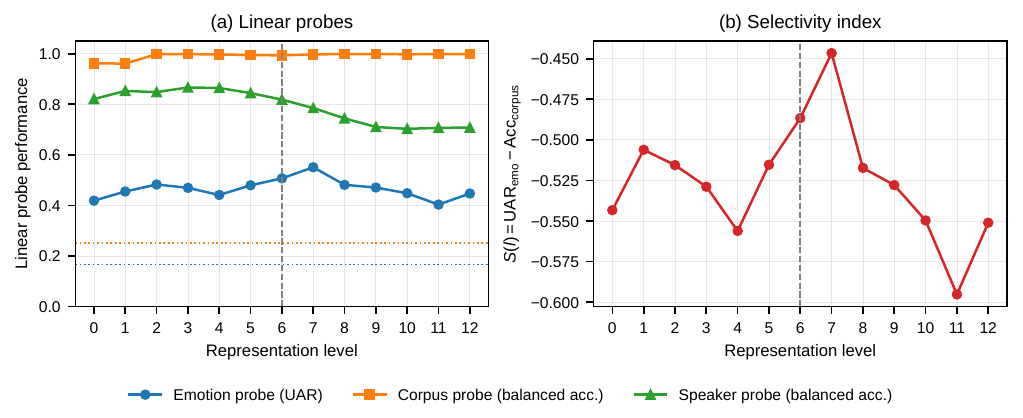}
\caption{Layer-wise linear probing of WavLM representation levels. (a) Emotion probe UAR (mean over the three target corpora), corpus probe and speaker probe balanced accuracy; dotted lines indicate chance level for the emotion (1/6) and corpus (1/4) probes. (b) Selectivity index $S(l)=\mathrm{UAR}_{\mathrm{emo}}(l)-\mathrm{Acc}_{\mathrm{corpus}}(l)$. The dashed vertical line marks Layer~6}\label{fig:probes}
\end{figure*}

The results are shown in Fig.~\ref{fig:probes} and listed in Table~\ref{tab:probes} (Appendix~\ref{app:layers}). The emotion probe attained its highest mean target-corpus UAR at $L_7$ (55.1\%), followed by $L_6$ (50.7\%), in line with the intermediate-layer peak observed with the H2 architecture. Corpus identity, however, was almost perfectly decodable at every level (balanced accuracy 96.1--99.8\%), and the proxy A-distance remained close to its maximum of 2 throughout (1.90--1.99), indicating that the four corpora remain linearly separable at all levels, including $L_6$. The MMD$^2$ decreased moderately with depth, from 0.41 at $L_2$ to 0.26--0.30 at $L_9$--$L_{12}$, without a minimum at $L_6$. Speaker decodability declined from 86.7\% at $L_3$ to approximately 70\% at $L_9$--$L_{12}$. Consequently, $S(l)$ was negative at every level and peaked at $L_7$, where it was driven by the higher emotion UAR rather than by reduced corpus decodability. These results do not support the hypothesis that the advantage of intermediate levels arises from reduced corpus information: corpus identity remains highly recoverable at all levels. Instead, the intermediate levels $L_6$--$L_7$ combine the highest linearly decodable emotion information with the onset of a decline in speaker information. The difference between the probe optimum ($L_7$) and the H2 optimum ($L_6$) is likely attributable to the different classifiers, a linear model on time-averaged features versus a recurrent and attention-based model on frame-level sequences, and indicates that the precise optimal level within this intermediate range depends on the downstream model.

\subsection{Representation Visualisation}

\begin{figure*}[h]
\centering
\includegraphics[width=\textwidth]{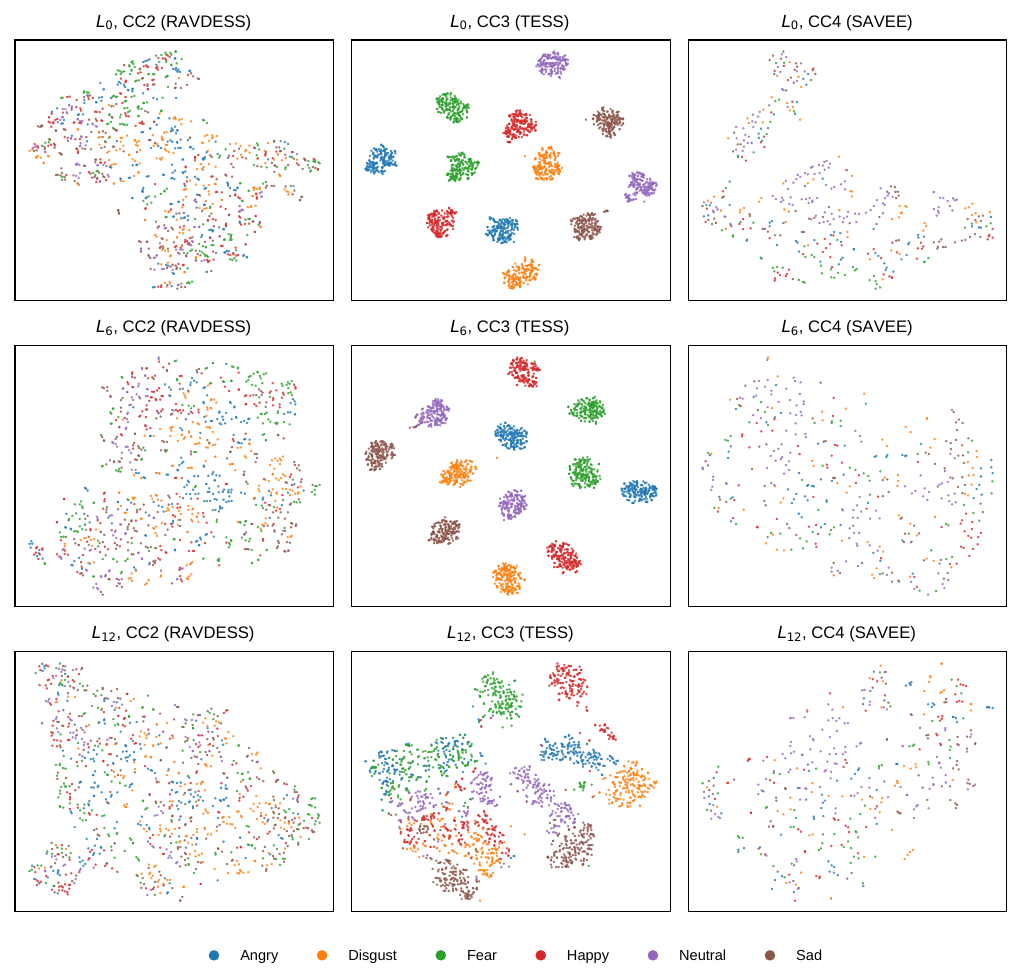}
\caption{t-SNE projections of time-averaged WavLM representations at levels $L_0$, $L_6$, and $L_{12}$ for the three cross-corpus test sets. Each row corresponds to one representation level and each column to one scenario (CC2: RAVDESS, CC3: TESS, CC4: SAVEE). Colours denote emotion classes. Projections were computed on up to 2,000 randomly sampled test utterances per scenario (standardised features reduced to 50 dimensions by PCA; perplexity 30, PCA initialisation, automatic learning rate, random state 0)}\label{fig:tsne}
\end{figure*}

Figure~\ref{fig:tsne} presents t-distributed stochastic neighbour embedding (t-SNE) \cite{vandermaaten2008tsne} projections of time-averaged WavLM representations at levels $L_0$, $L_6$, and $L_{12}$ for the three cross-corpus test sets, and Fig.~\ref{fig:tsne_id} (Appendix~\ref{app:extra}) shows the same projections coloured by speaker and, for TESS, by spoken word. In CC2 (RAVDESS) and CC4 (SAVEE), emotion classes overlap considerably at all three levels; at $L_0$ in CC4, the most clearly separated group corresponds to a single speaker rather than to an emotion class (Fig.~\ref{fig:tsne_id}). In CC3 (TESS), by contrast, the projections at $L_0$ and $L_6$ consist of twelve compact, well-separated clusters, each containing a single emotion class from a single speaker. To quantify this structure, $k$-means clustering ($k=12$, corresponding to two speakers $\times$ six emotions) was applied to the standardised 768-dimensional TESS representations. At $L_0$, the clusters were almost perfectly aligned with speaker--emotion combinations (normalised mutual information, NMI, 0.97; mean cluster purity 0.998 for speaker and 0.989 for emotion), whereas they were unrelated to word identity (NMI 0.05; mean word purity 0.01). The same held at $L_6$ (NMI 0.99), while the alignment was weaker at $L_{12}$ (NMI 0.68). The TESS clusters therefore encode speaker--emotion combinations rather than lexical content. Notably, although emotion classes are already well separated within TESS at $L_0$, the target-corpus UAR at $L_0$ in CC3 is only 51.6\% (Table~\ref{tab:layers}), indicating that within-corpus separability does not imply that the emotion boundaries learned on the source corpus transfer to the target corpus. Uniform manifold approximation and projection (UMAP) \cite{mcinnes2018umap} of the Layer~6 representations (15 neighbours, minimum distance 0.1, random state 0) yielded the same qualitative picture: compact, well-separated clusters in CC3 and largely overlapping classes in CC2 and CC4. These visual patterns should be interpreted with caution, as t-SNE and UMAP layouts depend on their hyperparameters.
\subsection{Layer 6 vs.\ Weighted Aggregation}\label{sec:l6_vs_ws}

Table~\ref{tab:comparison} compares Layer~6 with the learnable weighted aggregation of all 13 representation levels (WS) using the H2 architecture. Because a three-seed comparison provides insufficient statistical power, this comparison was repeated with five random seeds (42, 123, 2026, 7, and 77), with both configurations retrained from scratch for all five seeds; because GPU training is not bit-wise deterministic, the values obtained for seeds 42, 123, and 2026 differ slightly from those underlying Tables~\ref{tab:heads}, \ref{tab:layers}, and~\ref{tab:val_layers}. Layer~6 exceeded WS in CC2 (60.3\% vs.\ 59.1\%, $+$1.3 UAR points), produced a lower UAR in CC3 (59.3\% vs.\ 62.0\%, $-$2.7 points), and performed almost identically in CC4 (52.9\% vs.\ 53.0\%, $-$0.1 points). Averaged across the three scenarios, Layer~6 achieved a mean UAR of 57.5\% compared with 58.0\% for WS ($-$0.5 points). Paired $t$-tests across seeds did not indicate a significant difference in any scenario (CC2: $t(4)=0.54$, $p=0.62$; CC3: $t(4)=-0.99$, $p=0.38$; CC4: $t(4)=-0.09$, $p=0.94$). Because a non-significant difference does not establish equivalence, equivalence was tested explicitly using the two one-sided tests (TOST) procedure \cite{schuirmann1987,lakens2017equivalence} with a pre-specified margin of $\pm$2 UAR points. At the seed level, equivalence was established only in CC4 ($p_{\mathrm{TOST}}=0.020$) and not in CC2 ($p_{\mathrm{TOST}}=0.39$), CC3 ($p_{\mathrm{TOST}}=0.60$), or for the scenario-averaged UAR ($p_{\mathrm{TOST}}=0.21$). As a complementary analysis of test-sample variability, a speaker-blocked bootstrap of the seed-averaged UAR difference yielded a 90\% confidence interval of $[-1.61, +0.67]$ points for the scenario mean, which lies within the $\pm$2-point margin, whereas neither the CC2 nor the CC4 interval did (CC2: $[-0.31, +3.00]$; CC4: $[-2.36, +3.22]$); for CC3, a speaker-blocked bootstrap is not informative, because the two TESS speakers admit only three distinct resamples. Taken together, the mean UAR difference between Layer~6 and WS is small, but equivalence within $\pm$2 UAR points is not established across training seeds. The comparison is therefore inconclusive with respect to UAR.
Because the seed-level standard deviations in Table~\ref{tab:comparison} reflect only training variability, the uncertainty arising from the limited number of target speakers was additionally quantified with a speaker-blocked bootstrap \cite{efron1993bootstrap,bisani2004bootstrap} (10,000 resamples of test speakers, with the five seeds averaged within each resample). The resulting 95\% confidence intervals of the seed-averaged UAR were considerably wider than the seed-level spread: for Layer~6, [56.2, 64.1]\% in CC2 (24 speakers), [41.6, 60.2]\% in CC4 (4 speakers), and [52.3, 62.5]\% for the scenario mean; for WS, [54.6, 63.5]\%, [41.6, 60.7]\%, and [53.1, 62.6]\%, respectively. For CC3, an utterance-level bootstrap, which underestimates speaker-level uncertainty, yields [58.1, 60.5]\% for Layer~6 and [60.9, 63.1]\% for WS. 

Table~\ref{tab:efficiency} reports the end-to-end inference cost of the two configurations. Truncating the encoder after the sixth Transformer block left the $L_6$ representation unchanged (maximum absolute difference of 0) and reproduced the stored test predictions of the corresponding trained models for all 200 utterances, so the efficiency gain is obtained without any change in output. The truncated configuration reduced the number of encoder parameters by 45.1\% (from 94.4\,M to 51.9\,M), the FLOPs per 4-s utterance by 30.5\% (from 57.8 to 40.2 GFLOPs), and the peak GPU memory during inference by 34.9\% (from 440 to 286\,MB). The median end-to-end latency decreased by 33.3\% on the GPU (from 24.0 to 16.0\,ms) and by 30.4\% on the CPU (from 175.8 to 122.4\,ms), corresponding to real-time factors of 0.031 and 0.044 on the CPU for the truncated and full configurations, respectively. The FLOP reduction is smaller than the 50\% reduction in Transformer depth because the convolutional feature encoder and the positional convolutional embedding are retained.

The control measurement clarifies the source of the gain. With the representations already resident in GPU memory, the downstream architecture required 5.34\,ms with weighted aggregation and 5.29\,ms with Layer~6, a difference of less than 1\%. The weighted sum itself therefore contributes negligibly to computation, and a comparison restricted to the downstream stage with pre-extracted representations would mainly reflect the cost of loading and transferring 13 instead of one representation tensor rather than a difference in computation. The practical efficiency advantage of Layer~6 arises instead from the fact that, once a single intermediate layer is used, the upper half of the encoder does not need to be executed at all. Overall, these results indicate that the principal advantage of Layer~6 lies in reduced inference cost, obtained at a small and statistically inconclusive difference in UAR, positioning encoder truncation at an intermediate layer as a computationally efficient alternative to full multi-layer aggregation under the evaluated frozen WavLM configuration.

\begin{table*}[h]
\caption{Comparison of Layer 6 and learnable weighted aggregation (WS) of all 13 representation levels using the H2 architecture. Val UAR is computed on the source-corpus validation split; UAR, Acc (accuracy) and F1 (macro-F1) are computed on the held-out target corpus. Results are reported as mean $\pm$ std over five random seeds (42, 123, 2026, 7, 77), all retrained independently of the three-seed runs in Tables~\ref{tab:heads} and~\ref{tab:layers}. Bold indicates the best mean value per column}\label{tab:comparison}
\setlength{\tabcolsep}{3pt}%
\begin{tabular*}{\textwidth}{@{\extracolsep\fill}llcccc@{\extracolsep\fill}}
\toprule
Method & Scenario & Val UAR & UAR & Acc & F1 \\
\midrule
\multirow{4}{*}{Weighted Sum} & CC2 & 0.721 $\pm$ 0.005 & 0.591 $\pm$ 0.036 & 0.586 $\pm$ 0.031 & 0.569 $\pm$ 0.035 \\
 & CC3 & 0.728 $\pm$ 0.004 & 0.620 $\pm$ 0.024 & 0.620 $\pm$ 0.024 & 0.588 $\pm$ 0.030 \\
 & CC4 & 0.711 $\pm$ 0.009 & 0.530 $\pm$ 0.013 & 0.564 $\pm$ 0.017 & 0.519 $\pm$ 0.018 \\
 & \textbf{Mean} & \textbf{0.720} & \textbf{0.580} & \textbf{0.590} & \textbf{0.559} \\
\midrule
\multirow{4}{*}{Layer 6} & CC2 & 0.711 $\pm$ 0.004 & 0.603 $\pm$ 0.013 & 0.589 $\pm$ 0.012 & 0.567 $\pm$ 0.015 \\
 & CC3 & 0.720 $\pm$ 0.003 & 0.593 $\pm$ 0.051 & 0.593 $\pm$ 0.051 & 0.567 $\pm$ 0.053 \\
 & CC4 & 0.720 $\pm$ 0.004 & 0.529 $\pm$ 0.012 & 0.552 $\pm$ 0.018 & 0.523 $\pm$ 0.012 \\
 & Mean & 0.717 & 0.575 & 0.578 & 0.552 \\
\bottomrule
\end{tabular*}
\end{table*}

\begin{table*}[h]
\caption{End-to-end inference cost from raw waveform to prediction for the full configuration (all 12 Transformer layers, weighted sum of 13 representation levels, H2) and the truncated configuration (first 6 Transformer layers, Layer~6, H2). Latencies are medians with interquartile ranges; the measurement protocol is described in Section~\ref{sec:layersel}. RTF: real-time factor. The last row times the downstream architecture alone, with the representations already in GPU memory}\label{tab:efficiency}
\setlength{\tabcolsep}{3pt}%
\begin{tabular*}{\textwidth}{@{\extracolsep\fill}lccc@{\extracolsep\fill}}
\toprule
Metric & \makecell{Full\\(12 layers + WS)} & \makecell{Truncated\\(6 layers + $L_6$)} & \makecell{Reduction\\(\%)} \\
\midrule
Encoder parameters (M) & 94.4 & 51.9 & 45.1 \\
Total parameters (M) & 97.9 & 55.3 & 43.5 \\
GFLOPs per 4-s utterance & 57.8 & 40.2 & 30.5 \\
Peak GPU memory (MB) & 440 & 286 & 34.9 \\
GPU latency (ms) & 24.0 [23.7, 24.3] & 16.0 [15.8, 16.3] & 33.3 \\
GPU RTF & 0.0060 & 0.0040 & -- \\
CPU latency (ms) & 175.8 [171.3, 208.3] & 122.4 [120.8, 135.7] & 30.4 \\
CPU RTF & 0.0440 & 0.0306 & -- \\
Downstream only, on GPU (ms) & 5.34 [5.30, 5.39] & 5.29 [5.22, 5.34] & 0.9 \\
\bottomrule
\end{tabular*}
\end{table*}
\subsection{Per-class Analysis of the Final Configuration}\label{sec:perclass}

\begin{figure*}[h]
\centering
\includegraphics[width=\textwidth]{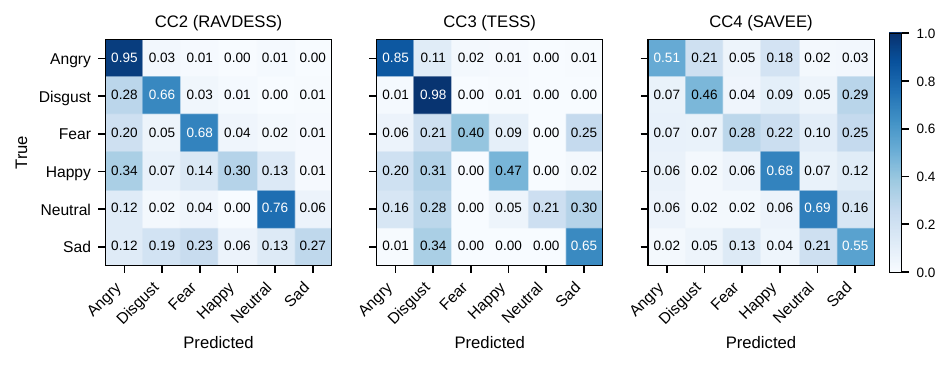}
\caption{Row-normalised confusion matrices of the final configuration (Layer~6 with the H2 architecture) on the CC2 (RAVDESS), CC3 (TESS), and CC4 (SAVEE) test sets, averaged over five random seeds (42, 123, 2026, 7, 77). Rows denote true classes and columns predicted classes}\label{fig:confusion}
\end{figure*}

Fig.~\ref{fig:confusion} shows the row-normalised confusion matrices of the final configuration (Layer~6 with the H2 architecture), averaged over the five seeds used in Table~\ref{tab:comparison}, and Table~\ref{tab:perclass} (Appendix~\ref{app:extra}) reports the corresponding per-class recall and F1. Performance differed markedly across classes, and the dominant error patterns were scenario-specific. In CC2 (RAVDESS), predictions were biased towards \emph{angry}, which received 35\% of all predictions although it accounts for 18\% of the test set; happy, disgust, and fear utterances were frequently predicted as angry, and happy and sad attained the lowest recall (30.3\% and 27.1\%). In CC3 (TESS), the classifier favoured \emph{disgust}, which received 37\% of all predictions against a true share of 17\%, and neutral attained the lowest recall across all classes and scenarios (21.1\%), being predicted mainly as disgust or sad. In CC4 (SAVEE), errors were more evenly distributed: fear had the lowest recall (28.0\%), and neutral and sad were partly confused with each other.

To quantify the shift of the predicted class distribution, the total variation (TV) distance between the seed-averaged predicted class proportions and the true class proportions of each target test set was computed. The TV distance was 0.228 in CC2, 0.290 in CC3, and 0.127 in CC4. By comparison, the true class distributions of the target test sets differ only slightly from the source-corpus training prior in CC2 and CC3 (TV 0.066 and 0.021) and more substantially in CC4 (0.140), where SAVEE contains twice as many neutral utterances as utterances of each other class. The predicted distributions were also far from the source-corpus prior (TV 0.234, 0.278, and 0.187), with distances similar to or larger than those to the target distribution. The prediction shift therefore does not reflect a collapse towards the source-corpus class prior, which is nearly uniform, but a scenario-specific over-prediction of a single class (angry in CC2 and disgust in CC3). One possible explanation is that corpus-specific acoustic characteristics of the target recordings are interpreted by the classifier as emotion cues learned from the source corpora.
As a training-free baseline for correcting class-prior mismatch, post hoc logit adjustment \cite{menon2021logit} was applied to the saved test logits of both Layer~6 and WS: the logarithm of the source-corpus class prior, estimated from the training split of each scenario, was subtracted from the logits before the arg max operation (adjustment strength $\tau = 1$). As a diagnostic reference that uses target labels, an oracle variant additionally added the logarithm of the class prior of the target test set. As shown in Table~\ref{tab:logit} (Appendix~\ref{app:extra}), neither variant changed UAR appreciably: all changes were within $\pm$0.33 UAR points, and the mean UAR of Layer~6 remained 57.5\% under both adjustments. This outcome is consistent with the analysis above: the source-corpus prior is nearly uniform (class shares 0.15--0.17), so subtracting it barely alters the logits, and a global prior correction cannot remove a scenario-specific over-prediction of individual classes.

\subsection{Comparison with Prior Work and In-Domain Reference}
To the best of our knowledge, only Raskin \cite{raskin2026} evaluates the same four corpora under the same six-emotion cross-corpus protocol. In the single overlapping scenario (CC2: RAVDESS as target), and matching the metrics reported in that study, the final configuration attains an accuracy of 58.9\% and a macro-F1 of 56.7\% (Table~\ref{tab:comparison}), compared with 30.7\% and 20.8\% for the best model reported there (ResNet18 on mel-spectrograms). This comparison is indicative rather than controlled, as the two studies differ in input representation, preprocessing, and model selection.

As an in-domain reference point, the source-corpus validation splits, which are speaker-disjoint from the training data, give an approximate estimate of within-corpus performance for the same trained models. For the final configuration, the mean validation UAR was 71.7\% compared with a mean target-corpus UAR of 57.5\% (Table~\ref{tab:comparison}), a drop of 14.2 UAR points associated with the corpus shift (10.8, 12.7, and 19.1 points in CC2, CC3, and CC4, respectively). Because the validation UAR is the best-epoch value used for checkpoint selection and is measured on the source corpora rather than with a separately trained in-domain model for each target corpus, this gap is only an approximate indication of the cost of corpus mismatch.

As a classical reference, the 88 extended Geneva Minimalistic Acoustic Parameter Set (eGeMAPS) functionals \cite{eyben2016gemaps}, extracted with openSMILE \cite{eyben2010opensmile} from the same preprocessed recordings (excluding zero-padded regions), were classified with a support vector machine (SVM) with a radial basis function (RBF) kernel under the same cross-corpus partitions. Features were standardised using training-set statistics, classes were weighted inversely to their frequency, and the regularisation parameter $C$ was selected from $\{0.01, 0.1, 1, 10, 100\}$ using source-corpus validation UAR only. As shown in Table~\ref{tab:egemaps}, this baseline reached a mean validation UAR of 51.6\% but a mean target-corpus UAR of only 28.6\% (CC2: 29.4\%, CC3: 30.6\%, CC4: 25.7\%), compared with a chance level of 16.7\%. The WavLM-based configurations thus exceeded the classical baseline by 20.0 UAR points for WavLM with the simplest architecture (H0 with WavLM, 48.6\%) and by 28.9 points with the final configuration (57.5\%). Moreover, the drop from validation to target-corpus UAR was considerably larger for eGeMAPS (23.0 points) than for the final SSL configuration (14.2 points), indicating that the frozen SSL representations are substantially more robust to corpus shift than hand-crafted acoustic functionals in this setting. No speaker- or corpus-level feature normalisation was applied to either system, which may disadvantage the eGeMAPS baseline in particular.

\begin{table}[h]
\caption{Classical baseline: eGeMAPS functionals (88 features) with an RBF-kernel SVM under the same cross-corpus partitions. The regularisation parameter $C$ was selected on source-corpus validation UAR only. Val UAR is computed on the source-corpus validation split; UAR, Acc and F1 (macro-F1) on the held-out target corpus}\label{tab:egemaps}
\begin{tabular}{@{}lcccc@{}}
\toprule
Scenario & Val UAR & UAR & Acc & F1 \\
\midrule
CC2 & 0.514 & 0.294 & 0.300 & 0.238 \\
CC3 & 0.515 & 0.306 & 0.306 & 0.246 \\
CC4 & 0.519 & 0.257 & 0.250 & 0.238 \\
Mean & 0.516 & 0.286 & 0.285 & 0.241 \\
\bottomrule
\end{tabular}
\end{table}

\subsection{Limitations and Future Work}\label{sec:limitations}

This study has several limitations. First, all experiments used English acted speech, so the findings may not generalise to spontaneous or multilingual speech. CREMA-D was used with its intended labels, which agree only partially with its crowd-sourced perceived labels, particularly for audio-only presentation~\cite{cao2014}, and the contribution of individual preprocessing steps was not assessed through ablation. Second, only Base-size encoders were evaluated, and Layer~6 was selected using source-corpus validation UAR in three cross-corpus scenarios; the most effective layer may differ for larger models, other corpora, languages, or encoder families. Third, the encoders were kept frozen; fine-tuning and parameter-efficient adaptation methods were not evaluated. Fourth, inference cost was measured on an NVIDIA A100 GPU and a 6-thread cloud CPU with batch size 1 and fixed 4-s inputs, not on mobile, embedded, or streaming systems. Fifth, most comparisons were based on three random seeds and the Layer~6 versus weighted-aggregation comparison on five, which was insufficient to establish equivalence within $\pm$2 UAR points in most scenarios. Sixth, the encoder, downstream architecture, and representation level were selected in successive stages, so interactions between these factors, including the combination of H1 with Layer~6, were not evaluated. Finally, the CC3 and CC4 test sets contain only two and four speakers, respectively; their results therefore reflect a small and homogeneous speaker pool and should be interpreted with caution.

Future work could address these limitations by using spontaneous and multilingual speech, larger and fine-tuned SSL encoders, additional hardware platforms, and a larger number of random seeds.

\section{Conclusion}

This study presented a three-stage evaluation framework for frozen SSL-based cross-corpus SER, examining encoder selection, downstream architecture design, and representation layer selection under a shared experimental protocol. Among the three frozen SSL encoders evaluated, WavLM ranked highest on source-corpus validation UAR under the H0 baseline and was therefore selected, although wav2vec~2.0 attained a slightly higher mean target-corpus UAR. Among the three downstream architectures, H2, which combines BiLSTM with MHSA, attained the highest mean validation and target-corpus UAR, although its advantage over H1 was not statistically significant and depended on the target corpus. The layer-wise analysis of WavLM showed that Layer~6 attained a mean UAR within 0.5 points of full multi-layer aggregation (57.5\% vs.\ 58.0\% over five seeds), although formal equivalence within $\pm$2 UAR points was not established across seeds. Using Layer~6 allows the upper six Transformer blocks to be removed without changing its predictions, reducing end-to-end inference latency by 33\% on GPU and 30\% on CPU. Linear probing showed that this intermediate-layer advantage is not explained by reduced corpus information, which remained decodable at every level. All frozen SSL configurations outperformed an eGeMAPS baseline, by 20.0 UAR points for WavLM with the simplest architecture and by 28.9 points for the final configuration. Overall, the results indicate that, for cross-corpus SER with frozen WavLM representations, the upper half of the encoder can be removed with only a small and statistically inconclusive change in UAR relative to full aggregation, whereas the choices of encoder and downstream architecture have smaller and more corpus-dependent effects than their mean differences suggest.

\section*{Declarations}

\textbf{Funding.} No funding was received for conducting this study.

\textbf{Competing interests.} The authors declare that they have no conflict of interest.

\textbf{Ethics approval.} Not applicable. This study used publicly available, previously published speech emotion datasets and did not involve any new data collection from human participants.

\textbf{Consent to participate.} Not applicable.

\textbf{Consent for publication.} Not applicable.

\textbf{Data availability.} All datasets used in this study are publicly available: CREMA-D (\url{https://github.com/CheyneyComputerScience/CREMA-D}), RAVDESS (\url{https://doi.org/10.5281/zenodo.1188976}), TESS (\url{https://doi.org/10.5683/SP2/E8H2MF}), and SAVEE (\url{https://cvssp.org/savee/}).

\textbf{Code availability.} The code used in this study is publicly available on GitHub at \url{https://github.com/ser-project/frozen-ssl-cross-corpus-ser} and archived on Zenodo at \url{https://doi.org/10.5281/zenodo.24730658}.

\textbf{Author contributions.} All authors contributed to the study conception and design. Experiments, data analysis, and manuscript preparation were carried out collaboratively by all authors. All authors read and approved the final manuscript.

\textbf{Use of large language models.} Large language model tools (ChatGPT, OpenAI; Claude, Anthropic) were used for language editing, translation, drafting parts of the manuscript text, and checking the analysis code and the reported results. The study design, experiments, analyses, and interpretation of results are the work of the authors, who reviewed and revised all output of these tools and take full responsibility for the content of this article.


\clearpage
\onecolumn
\begin{appendices}
\section{Data and preprocessing statistics}\label{app:data}
\setcounter{table}{0}\setcounter{figure}{0}
\begin{center}
\captionof{table}{Distribution of retained recordings across the six shared emotion classes}\label{tab:emotions}
\begin{tabular*}{\linewidth}{@{\extracolsep\fill}lccccccc@{\extracolsep\fill}}
\toprule
Corpus & Angry & Disgust & Fear & Happy & Neutral & Sad & Total \\
\midrule
CREMA-D & 1,271 & 1,271 & 1,271 & 1,271 & 1,087 & 1,271 & 7,442 \\
RAVDESS & 192 & 192 & 192 & 192 & 96 & 192 & 1,056 \\
TESS & 400 & 400 & 400 & 400 & 400 & 400 & 2,400 \\
SAVEE & 60 & 60 & 60 & 60 & 120 & 60 & 420 \\
\midrule
Total & 1,923 & 1,923 & 1,923 & 1,923 & 1,703 & 1,923 & 11,318 \\
\bottomrule
\end{tabular*}
\end{center}
\vspace{6pt}
\begin{center}
\captionof{table}{Distribution of zero-padding and centre-cropping operations applied after silence trimming. Mean values are computed over affected recordings only}\label{tab:padding}
\resizebox{\linewidth}{!}{%
\begin{tabular}{@{}lcccccc@{}}
\hline
Corpus & N & Padded n (\%) & Cropped n (\%) & Unchanged & Mean pad (s) & Mean crop (s) \\
\hline
CREMA-D & 7,442 & 7,370 (99.03) & 71 (0.95) & 1 & 1.627 & 0.311 \\
RAVDESS & 1,056 & 1,055 (99.91) & 1 (0.09) & 0 & 2.088 & 0.248 \\
SAVEE & 420 & 345 (82.14) & 72 (17.14) & 3 & 1.432 & 0.660 \\
TESS & 2,400 & 2,400 (100.00) & 0 (0.00) & 0 & 2.020 & -- \\
\hline
Total & 11,318 & 11,170 (98.69) & 144 (1.27) & 4 & -- & -- \\
\hline
\end{tabular}%
}
\end{center}
\vspace{6pt}
\begin{center}
\includegraphics[width=\textwidth]{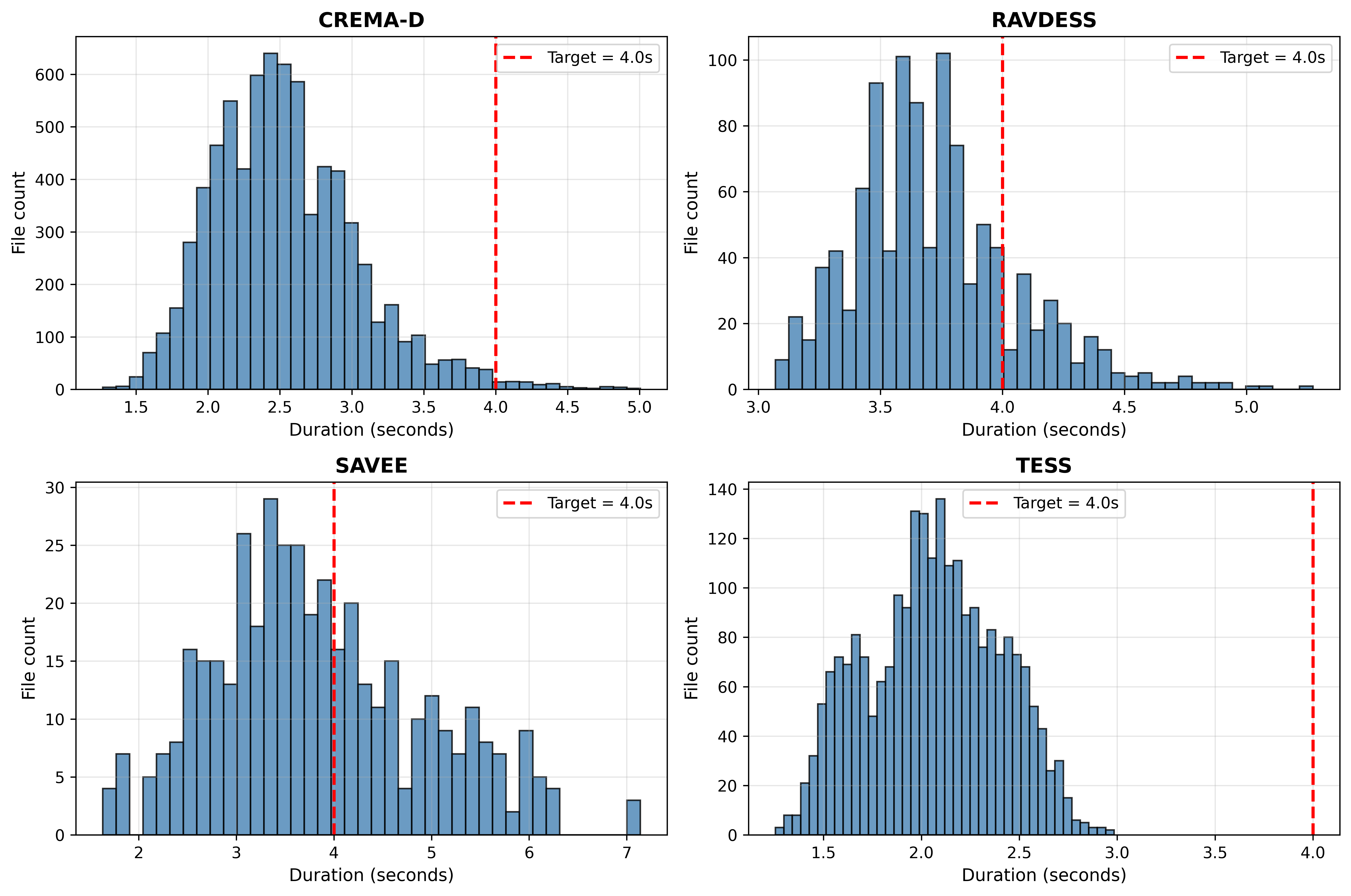}
\captionof{figure}{Duration distribution of retained recordings across the four datasets after silence trimming. The dashed line indicates the target duration of 4 seconds}\label{fig:duration}
\end{center}
\vspace{6pt}
\begin{center}
\captionof{table}{Layer-wise source-corpus \textbf{validation} UAR of WavLM representation levels using the H2 architecture, used as the layer selection criterion. Results are reported as mean $\pm$ std over three random seeds. Bold indicates the best result per column. Target-corpus test performance of all representation levels is reported in Table~\ref{tab:layers}}\label{tab:val_layers}
\begin{tabular*}{\linewidth}{@{\extracolsep\fill}lcccc@{}}
\toprule
Layer & CC2 & CC3 & CC4 & Mean \\
\midrule
$L_0$  & 0.633 $\pm$ 0.004 & 0.634 $\pm$ 0.010 & 0.624 $\pm$ 0.004 & 0.630 \\
$L_1$  & 0.664 $\pm$ 0.008 & 0.655 $\pm$ 0.010 & 0.651 $\pm$ 0.006 & 0.656 \\
$L_2$  & 0.673 $\pm$ 0.007 & 0.676 $\pm$ 0.003 & 0.682 $\pm$ 0.009 & 0.677 \\
$L_3$  & 0.677 $\pm$ 0.006 & 0.685 $\pm$ 0.002 & 0.692 $\pm$ 0.005 & 0.685 \\
$L_4$  & 0.693 $\pm$ 0.003 & 0.694 $\pm$ 0.004 & 0.692 $\pm$ 0.001 & 0.693 \\
$L_5$  & 0.705 $\pm$ 0.005 & 0.705 $\pm$ 0.010 & 0.710 $\pm$ 0.002 & 0.707 \\
$L_6$  & \textbf{0.712 $\pm$ 0.005} & \textbf{0.721 $\pm$ 0.002} & \textbf{0.714 $\pm$ 0.006} & \textbf{0.716} \\
$L_7$  & 0.695 $\pm$ 0.012 & 0.702 $\pm$ 0.006 & 0.695 $\pm$ 0.008 & 0.697 \\
$L_8$  & 0.696 $\pm$ 0.005 & 0.694 $\pm$ 0.005 & 0.695 $\pm$ 0.008 & 0.695 \\
$L_9$  & 0.693 $\pm$ 0.005 & 0.691 $\pm$ 0.007 & 0.689 $\pm$ 0.001 & 0.691 \\
$L_{10}$ & 0.688 $\pm$ 0.005 & 0.684 $\pm$ 0.004 & 0.682 $\pm$ 0.009 & 0.684 \\
$L_{11}$ & 0.691 $\pm$ 0.005 & 0.694 $\pm$ 0.005 & 0.686 $\pm$ 0.005 & 0.690 \\
$L_{12}$ & 0.675 $\pm$ 0.007 & 0.665 $\pm$ 0.006 & 0.667 $\pm$ 0.004 & 0.669 \\
\bottomrule
\end{tabular*}
\end{center}

\clearpage
\section{Layer-wise results}\label{app:layers}
\setcounter{table}{0}\setcounter{figure}{0}
\begin{center}
\captionof{table}{Layer-wise cross-corpus test performance of WavLM representation levels using the H2 architecture, including UAR, accuracy (Acc), and macro-F1 (F1). Results are reported as mean $\pm$ std over three random seeds. Bold indicates the highest UAR per column}\label{tab:layers_full}
\resizebox{\textwidth}{!}{%
\begin{tabular}{lcccccccccc}
\toprule
 & \multicolumn{3}{c}{CC2 (RAVDESS)} & \multicolumn{3}{c}{CC3 (TESS)} & \multicolumn{3}{c}{CC4 (SAVEE)} & \\
\cmidrule(lr){2-4}\cmidrule(lr){5-7}\cmidrule(lr){8-10}
Layer & UAR & Acc & F1 & UAR & Acc & F1 & UAR & Acc & F1 & \makecell{Mean\\UAR} \\
\midrule
$L_0$ & 0.433$\pm$0.019 & 0.438$\pm$0.023 & 0.416$\pm$0.030 & 0.516$\pm$0.012 & 0.516$\pm$0.012 & 0.419$\pm$0.020 & 0.308$\pm$0.015 & 0.289$\pm$0.008 & 0.269$\pm$0.009 & 0.419 \\
$L_1$ & 0.542$\pm$0.040 & 0.536$\pm$0.034 & 0.515$\pm$0.039 & 0.544$\pm$0.023 & 0.544$\pm$0.023 & 0.480$\pm$0.035 & 0.382$\pm$0.020 & 0.374$\pm$0.019 & 0.352$\pm$0.020 & 0.489 \\
$L_2$ & 0.581$\pm$0.012 & 0.559$\pm$0.010 & 0.535$\pm$0.014 & 0.527$\pm$0.029 & 0.527$\pm$0.029 & 0.457$\pm$0.021 & 0.433$\pm$0.025 & 0.434$\pm$0.044 & 0.413$\pm$0.034 & 0.514 \\
$L_3$ & 0.576$\pm$0.009 & 0.561$\pm$0.010 & 0.533$\pm$0.018 & 0.493$\pm$0.025 & 0.493$\pm$0.025 & 0.429$\pm$0.030 & 0.440$\pm$0.011 & 0.436$\pm$0.019 & 0.412$\pm$0.013 & 0.503 \\
$L_4$ & 0.606$\pm$0.010 & 0.599$\pm$0.010 & 0.583$\pm$0.010 & 0.476$\pm$0.007 & 0.476$\pm$0.007 & 0.422$\pm$0.012 & 0.465$\pm$0.022 & 0.464$\pm$0.027 & 0.451$\pm$0.024 & 0.516 \\
$L_5$ & 0.607$\pm$0.026 & 0.602$\pm$0.024 & 0.592$\pm$0.029 & 0.519$\pm$0.078 & 0.519$\pm$0.078 & 0.476$\pm$0.083 & 0.485$\pm$0.014 & 0.512$\pm$0.018 & 0.479$\pm$0.007 & 0.537 \\
$L_6$ & \textbf{0.609$\pm$0.011} & 0.593$\pm$0.013 & 0.569$\pm$0.017 & \textbf{0.617$\pm$0.043} & 0.617$\pm$0.043 & 0.593$\pm$0.042 & \textbf{0.526$\pm$0.014} & 0.555$\pm$0.026 & 0.518$\pm$0.013 & \textbf{0.584} \\
$L_7$ & 0.526$\pm$0.045 & 0.518$\pm$0.029 & 0.487$\pm$0.039 & 0.535$\pm$0.019 & 0.535$\pm$0.019 & 0.474$\pm$0.017 & 0.504$\pm$0.007 & 0.545$\pm$0.013 & 0.495$\pm$0.011 & 0.522 \\
$L_8$ & 0.477$\pm$0.008 & 0.473$\pm$0.008 & 0.450$\pm$0.010 & 0.477$\pm$0.043 & 0.477$\pm$0.043 & 0.429$\pm$0.057 & 0.481$\pm$0.027 & 0.521$\pm$0.022 & 0.471$\pm$0.037 & 0.478 \\
$L_9$ & 0.481$\pm$0.050 & 0.475$\pm$0.045 & 0.452$\pm$0.053 & 0.454$\pm$0.006 & 0.454$\pm$0.006 & 0.363$\pm$0.014 & 0.484$\pm$0.011 & 0.527$\pm$0.012 & 0.477$\pm$0.012 & 0.473 \\
$L_{10}$ & 0.524$\pm$0.042 & 0.515$\pm$0.035 & 0.493$\pm$0.040 & 0.330$\pm$0.032 & 0.330$\pm$0.032 & 0.241$\pm$0.026 & 0.469$\pm$0.005 & 0.518$\pm$0.009 & 0.460$\pm$0.005 & 0.441 \\
$L_{11}$ & 0.440$\pm$0.044 & 0.454$\pm$0.038 & 0.407$\pm$0.038 & 0.469$\pm$0.030 & 0.469$\pm$0.030 & 0.401$\pm$0.024 & 0.466$\pm$0.017 & 0.506$\pm$0.017 & 0.465$\pm$0.015 & 0.458 \\
$L_{12}$ & 0.430$\pm$0.047 & 0.430$\pm$0.039 & 0.402$\pm$0.051 & 0.439$\pm$0.051 & 0.439$\pm$0.051 & 0.370$\pm$0.051 & 0.420$\pm$0.016 & 0.480$\pm$0.022 & 0.419$\pm$0.018 & 0.430 \\
\bottomrule
\end{tabular}%
}
\end{center}
\vspace{6pt}
\begin{center}
\captionof{table}{Layer-wise linear probing of WavLM representation levels. Emotion: target-corpus UAR of the emotion probe in each scenario and their mean; Corpus and Speaker: balanced accuracy of the corpus (4-class) and speaker (121-class) probes; $S(l)=\mathrm{UAR}_{\mathrm{emo}}-\mathrm{Acc}_{\mathrm{corpus}}$; A-dist and MMD$^2$: mean proxy A-distance and squared maximum mean discrepancy over the six corpus pairs. Bold indicates the best value per column (highest for emotion UAR and $S(l)$; lowest for the remaining columns)}\label{tab:probes}
\setlength{\tabcolsep}{3pt}%
\begin{tabular*}{\linewidth}{@{\extracolsep\fill}lccccccccc@{\extracolsep\fill}}
\toprule
 & \multicolumn{4}{c}{Emotion UAR} & & & & & \\
\cmidrule{2-5}
Level & CC2 & CC3 & CC4 & Mean & Corpus & Speaker & $S(l)$ & A-dist & MMD$^2$ \\
\midrule
$L_{0}$ & 0.429 & 0.519 & 0.308 & 0.419 & 0.962 & 0.820 & $-$0.543 & \textbf{1.900} & 0.362 \\
$L_{1}$ & 0.490 & 0.514 & 0.361 & 0.455 & \textbf{0.961} & 0.853 & $-$0.506 & 1.954 & 0.393 \\
$L_{2}$ & 0.526 & 0.616 & 0.306 & 0.483 & 0.998 & 0.848 & $-$0.516 & 1.984 & 0.410 \\
$L_{3}$ & 0.524 & 0.559 & 0.325 & 0.469 & 0.998 & 0.867 & $-$0.529 & 1.992 & 0.373 \\
$L_{4}$ & 0.539 & 0.451 & 0.333 & 0.441 & 0.997 & 0.864 & $-$0.556 & 1.992 & 0.348 \\
$L_{5}$ & \textbf{0.557} & 0.485 & 0.396 & 0.479 & 0.995 & 0.844 & $-$0.515 & 1.984 & 0.323 \\
$L_{6}$ & 0.549 & 0.528 & 0.443 & 0.507 & 0.993 & 0.818 & $-$0.487 & 1.963 & 0.312 \\
$L_{7}$ & 0.532 & \textbf{0.622} & \textbf{0.499} & \textbf{0.551} & 0.997 & 0.785 & \textbf{$-$0.447} & 1.990 & 0.305 \\
$L_{8}$ & 0.499 & 0.483 & 0.461 & 0.481 & 0.998 & 0.744 & $-$0.517 & 1.986 & 0.312 \\
$L_{9}$ & 0.523 & 0.488 & 0.401 & 0.470 & 0.998 & 0.710 & $-$0.528 & 1.991 & \textbf{0.263} \\
$L_{10}$ & 0.543 & 0.420 & 0.382 & 0.448 & 0.998 & \textbf{0.703} & $-$0.550 & 1.992 & 0.265 \\
$L_{11}$ & 0.429 & 0.414 & 0.367 & 0.403 & 0.998 & 0.707 & $-$0.595 & 1.993 & 0.274 \\
$L_{12}$ & 0.544 & 0.396 & 0.400 & 0.447 & 0.998 & 0.708 & $-$0.551 & 1.991 & 0.299 \\
\bottomrule
\end{tabular*}
\end{center}

\clearpage
\section{Additional analyses}\label{app:extra}
\setcounter{table}{0}\setcounter{figure}{0}
\begin{center}
\captionof{table}{Per-class recall and F1 of the final configuration (Layer~6 with the H2 architecture) on the three target corpora. Results are reported as mean $\pm$ std over five random seeds (42, 123, 2026, 7, 77)}\label{tab:perclass}
\resizebox{\linewidth}{!}{%
\begin{tabular}{@{}lcccccc@{}}
\toprule
 & \multicolumn{2}{c}{CC2 (RAVDESS)} & \multicolumn{2}{c}{CC3 (TESS)} & \multicolumn{2}{c}{CC4 (SAVEE)} \\
\cmidrule{2-3}\cmidrule{4-5}\cmidrule{6-7}
Emotion & Recall & F1 & Recall & F1 & Recall & F1 \\
\midrule
Angry & 0.947 $\pm$ 0.016 & 0.642 $\pm$ 0.023 & 0.847 $\pm$ 0.041 & 0.743 $\pm$ 0.018 & 0.513 $\pm$ 0.087 & 0.554 $\pm$ 0.068 \\
Disgust & 0.662 $\pm$ 0.071 & 0.660 $\pm$ 0.033 & 0.980 $\pm$ 0.017 & 0.616 $\pm$ 0.070 & 0.460 $\pm$ 0.033 & 0.499 $\pm$ 0.014 \\
Fear & 0.676 $\pm$ 0.045 & 0.640 $\pm$ 0.013 & 0.398 $\pm$ 0.088 & 0.552 $\pm$ 0.085 & 0.280 $\pm$ 0.050 & 0.350 $\pm$ 0.032 \\
Happy & 0.303 $\pm$ 0.106 & 0.416 $\pm$ 0.099 & 0.466 $\pm$ 0.146 & 0.564 $\pm$ 0.100 & 0.677 $\pm$ 0.034 & 0.582 $\pm$ 0.019 \\
Neutral & 0.760 $\pm$ 0.066 & 0.642 $\pm$ 0.018 & 0.211 $\pm$ 0.064 & 0.344 $\pm$ 0.088 & 0.692 $\pm$ 0.069 & 0.720 $\pm$ 0.041 \\
Sad & 0.271 $\pm$ 0.053 & 0.405 $\pm$ 0.060 & 0.653 $\pm$ 0.139 & 0.580 $\pm$ 0.095 & 0.553 $\pm$ 0.019 & 0.434 $\pm$ 0.028 \\
\bottomrule
\end{tabular}%
}
\end{center}
\vspace{6pt}
\begin{center}
\captionof{table}{Effect of class-prior logit adjustment on target-corpus UAR (\%). Base: original predictions; Prior: logits adjusted by subtracting the log source-corpus class prior; Oracle: additionally adding the log target class prior, which uses target labels and is reported only as a diagnostic reference. Values are means over five random seeds}\label{tab:logit}
\begin{tabular}{@{}llccc@{}}
\toprule
Method & Scenario & Base & Prior & Oracle \\
\midrule
\multirow{4}{*}{Layer 6} & CC2 & 60.33 & 60.35 & 60.43 \\
 & CC3 & 59.27 & 59.37 & 59.37 \\
 & CC4 & 52.92 & 52.86 & 52.69 \\
 & Mean & 57.51 & 57.52 & 57.50 \\
\midrule
\multirow{4}{*}{WS} & CC2 & 59.06 & 59.06 & 58.87 \\
 & CC3 & 62.01 & 62.15 & 62.15 \\
 & CC4 & 52.97 & 53.06 & 52.64 \\
 & Mean & 58.01 & 58.09 & 57.89 \\
\bottomrule
\end{tabular}
\end{center}
\vspace{6pt}
\begin{center}
\includegraphics[width=\textwidth]{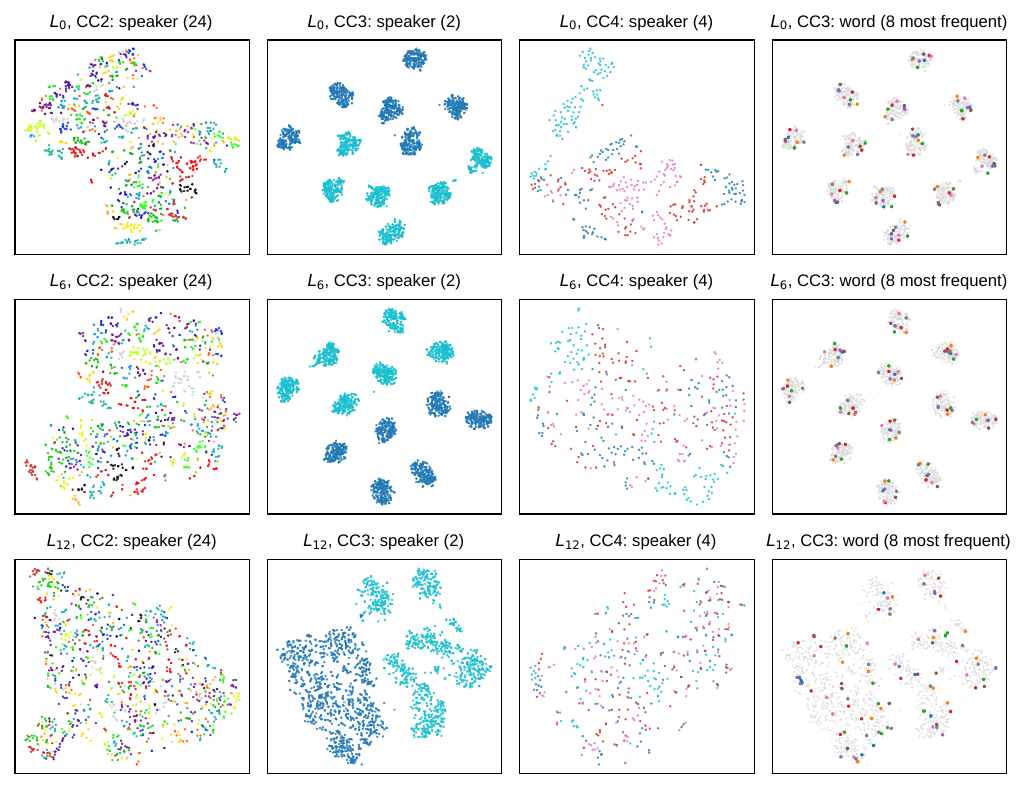}
\captionof{figure}{The t-SNE projections of Fig.~\ref{fig:tsne} coloured by speaker identity (first three columns; number of test speakers in parentheses) and, for the TESS test set, by spoken word (fourth column; the eight most frequent words are coloured and all others are shown in grey). Each row corresponds to one representation level}\label{fig:tsne_id}
\end{center}
\end{appendices}
\twocolumn

\bibliography{sn-bibliography}
\end{document}